\pdfoutput=1
\documentclass{article}

\usepackage{arxiv}

\usepackage[utf8]{inputenc}
\usepackage[T1]{fontenc}
\usepackage[dvipsnames]{xcolor}
\usepackage{graphicx}
\usepackage{amsmath,amssymb}
\usepackage{multirow}
\usepackage{subcaption}
\usepackage{booktabs}
\usepackage{microtype}
\usepackage[round]{natbib}
\usepackage[colorlinks=true,urlcolor=blue,citecolor=black,linkcolor=black]{hyperref}
\usepackage{doi}
\usepackage{authblk}

\newcommand{\SPEED}{\textsc{speed}}
\newcommand{\Mw}{\ensuremath{M_\mathrm{w}}}
\newcommand{\bdot}{\boldsymbol{\cdot}}

\title{Rapid prediction of seismic wavefields in 3D geological and topographical settings using a Tensorized Fourier Neural Operator}

\author[1]{Marco Migliavacca\thanks{Corresponding author. E-mail: \texttt{marco.migliavacca@polimi.it}}}
\author[1]{Luca Brambilla}
\author[2]{Filippo Gatti}
\author[3]{Andrea Manzoni}
\author[1]{Chiara Smerzini}
\author[1]{Attilio Frangi}
\affil[1]{Department of Civil and Environmental Engineering, Politecnico di Milano, Milan, Italy}
\affil[2]{LMPS -- Universit\'e Paris-Saclay, CentraleSup\'elec, ENS Paris-Saclay, CNRS, Gif-sur-Yvette, France}
\affil[3]{MOX -- Department of Mathematics, Politecnico di Milano, Milan, Italy}

\date{}

\renewcommand{\shorttitle}{TFNO for rapid 3D seismic wavefields}

\begin{document}

\maketitle

\begin{abstract}
Physics-based 3D simulations of seismic wave propagation provide realistic ground-motion predictions, but their computational cost limits their use when many earthquake scenarios must be explored. To address this, we develop a region-specific surrogate modelling framework based on neural operators to predict three-component displacement wavefields at the ground surface for prescribed 3D geological and topographical configurations, under varying earthquake scenarios of moment magnitude 4.6. The surrogate is based on the Tensorized Fourier Neural Operator (TFNO) and is trained on physics-based simulations that account for the source, path and local site conditions. To train and verify it, we introduce four benchmark datasets of 3D visco-elastic wave propagation, computed with the spectral-element code \SPEED{} up to a maximum frequency of 3~Hz, which represent idealized yet representative domains of increasing geomorphological complexity: a layered medium, an alluvial basin, a mountain ridge, and a combined basin--ridge setting. The surrogate captures the main features of the spatio-temporal evolution of ground motion up to the frequency limit of the model, with mean time--frequency envelope and phase goodness-of-fit scores between about 9.1 and 9.7 (on a 0--10 scale) across all four configurations. Its low-rank tensorized formulation reduces the number of trainable parameters by almost one order of magnitude compared with a standard Fourier neural operator of comparable accuracy. We further show that the surrogate can be trained with as few as 50 simulations per configuration, with goodness-of-fit scores that, although lower, remain within the range classified as excellent (above 8). With computational costs three to four orders of magnitude lower than those of physics-based simulations, the proposed approach is a promising tool for rapid, region-specific ground-motion prediction.
\end{abstract}


\section{Introduction}
\label{sec:intro}

Reliable prediction of strong ground motion is a key ingredient of seismic hazard and risk assessment, supporting risk-reduction policies as well as post-earthquake emergency planning and response. Unlike empirical approaches, physics-based numerical methods, such as finite-difference, finite-element and spectral-element methods \citep{Komatitsch2013,Petersson2012,mazzieriSPEEDSPectralElements2013}, simulate seismic wave propagation by directly solving the equations of elastodynamics in three-dimensional (3D) domains. Continued advances in high-performance computing (HPC) now allow these methods to simulate earthquakes in realistic settings, integrating realistic models of the seismic rupture, of wave propagation through heterogeneous media, and of local geological and topographic features, such as alluvial basins, together with their interaction with the built environment \citep{McCallen2020,Kato2020,smerzini2026Turchia}.

Despite their accuracy, physics-based simulations remain computationally demanding, particularly in source-to-site settings characterized by complex subsurface heterogeneities. Resolving wave propagation requires fine spatial and temporal discretizations, often resulting in simulation times of several hours or even days on modern HPC infrastructures. This limits their applicability in earthquake engineering, particularly when the uncertainty in the source parameters and in the subsurface conditions must be accounted for: exploring multiple earthquake scenarios requires repeated simulations, which quickly makes a systematic exploration of the parameter space computationally prohibitive. Moreover, the associated computational times hinder the use of physics-based approaches in time-critical applications, such as emergency response, where ground-motion estimates are needed shortly after an earthquake \citep{zuccolo2025urgentshake}.

Driven by recent advances in deep learning (DL), a promising strategy to overcome these limitations is the development of data-driven surrogate models trained on physics-based simulations, which, once trained, provide predictions at a negligible computational cost. For problems governed by partial differential equations, neural operators have emerged as a particularly suitable class of architectures, as they learn mappings between function spaces rather than between finite-dimensional vectors \citep{bhattacharya2021model,kovachki2023neuraloperator}. Among them, the Fourier Neural Operator \citep[FNO;][]{li2020fourier} has proved particularly successful across a range of scientific applications, including turbulence, multiphase flow and weather forecasting \citep{li2022fourierturb,wen2022u,kurth2023fourcastnet,wenRealtimeHighresolutionCO22023,tangMultifidelityFourierNeural2024}. In computational seismology, DL has been applied to the prediction of individual seismic signals and waveforms \citep{shi2024broadband,lyuRapidWavefieldForecasting2025,gabrielidis2025physics}, while the reconstruction of complete seismic wavefields has mostly relied on FNOs \citep{yang2021seismic,kongFeasibilityUsingFourier2023,zhang2023learning,li2023solving,zou2024deep,kongReducingFrequencyBias2025}.

Some existing approaches have been developed and tested using simplified formulations, such as the acoustic wave equation \citep{yang2021seismic,chengGenerativeWavePropagator2026}, or have focused on frequency-domain solutions based on the Helmholtz equation \citep{li2023solving,zou2024deep,kongReducingFrequencyBias2025}. While acoustic formulations do not capture the full range of elastic wave propagation phenomena, frequency-domain approaches pose some difficulties in view of their extension to non-linear problems.
On the other hand, a few recent studies have successfully addressed 3D elastic wave propagation directly in the time domain. \citet{lehmann20243d,lehmann2025multiple} showed that factorized and multiple-input FNOs can reproduce 3D elastic wavefields across a wide range of heterogeneous geologies and source configurations, trained on the HEMEW$^\mathrm{S}$-3D database \citep{lehmann2024synthetic}, and \citet{shiLargeScale3DGroundMotion2026} generated realistic regional ground-motion time histories over the San Francisco Bay Area with a generative operator model. These works demonstrate the potential of neural operators for physics-based ground-motion prediction, but they rely on large models with many trainable parameters, which in turn require very large training datasets. Generating datasets of this size entails a computational cost that is often prohibitive, particularly when each high-fidelity simulation requires hours of computation on many processors. Furthermore, the influence of specific geological (e.g. alluvial basin) and topographical features on the performance of neural-operator surrogates has not yet been systematically investigated, as the available datasets are not designed to study these effects separately.

\begin{figure}
    \centering
    \includegraphics[width=0.9\linewidth,height=0.6\textheight,keepaspectratio]{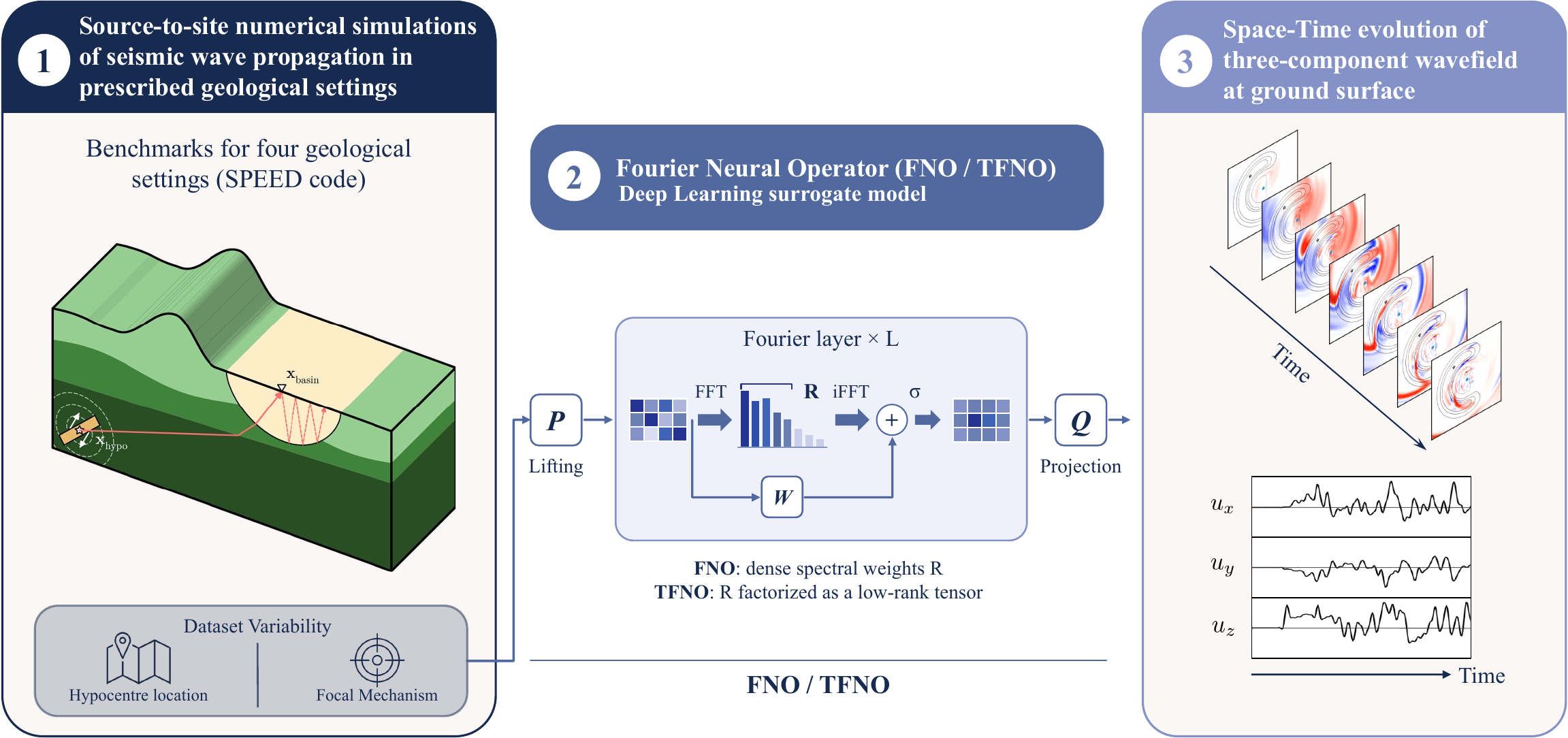}
    \caption{From physics-based simulation to rapid seismic wavefield prediction. \SPEED{} simulations for prescribed geological and topographic settings (benchmark datasets) are used to train a tensorized Fourier neural operator (TFNO) surrogate, which reconstructs the time evolution of the three-component ground-motion wavefield at the ground surface over extended areas for new earthquake scenarios.}
    \label{fig:framework}
\end{figure}

In this work, we develop and test compact neural operator architectures trained on full-order numerical simulations of visco-elastic seismic wave propagation in prescribed geological and topographical settings. In particular, we adopt the Tensorized Fourier Neural Operator \citep[TFNO;][]{kossaifi2023multi}, which represents the spectral weights of the FNO through a low-rank Tucker decomposition, substantially reducing the number of trainable parameters while retaining the expressive power of the spectral convolution.
The training datasets are generated with the spectral-element code \SPEED{}~\citep{mazzieriSPEEDSPectralElements2013}, and the surrogate learns the mapping from the earthquake source parameters to the resulting seismic displacement wavefield at ground surface for a prescribed geological configuration (e.g. a layered medium or an alluvial basin). In this framework, the geo-morphological configuration is kept fixed and variability arises from the earthquake source, which is modelled here as a point source. By focusing on a prescribed configuration, the framework is intended to provide region-specific ground-motion predictions for the seismotectonic and geological context under study, while limiting the number of simulations required for training. Furthermore, rather than providing only scalar ground-motion intensity measures (e.g. peak ground displacement or velocity), the surrogate reproduces the complete spatio-temporal evolution of the wavefield at ground surface, retaining information on phase, duration, frequency content and the spatial variability of ground motion. A graphical overview of the framework is given in Fig.~\ref{fig:framework}.

Within this framework, the present work makes three main contributions:

\begin{enumerate}
\item \textbf{Benchmark datasets for region-specific ground-motion prediction.} We introduce four datasets of 3D visco-elastic simulations of seismic wave propagation computed with \SPEED{}. Each dataset describes an idealized but physically representative region under varying earthquake source: a horizontally layered medium with 1D stratigraphy, an alluvial basin of canonical shape \citep{sanchez1995seismic} (3D stratigraphy), a mountain ridge (3D morphology), and a ridge extending along most of the rim of a basin. In all datasets, the earthquake source is modelled as a point source with fixed moment magnitude \Mw{} but varying hypocentre position and focal mechanism.  The datasets provide the three-component displacement time histories at the ground surface across the area under study at a structured grid of sites.
\item \textbf{Region-specific neural-operator surrogates.} On these datasets we train TFNO surrogates that map the source parameters to the full three-component displacement field at ground surface. We show that the TFNO achieves the same accuracy as the standard FNO while requiring almost an order of magnitude fewer trainable parameters.
\item \textbf{Performance assessment across geological configurations.} A separate surrogate is trained and evaluated on each benchmark, and its performance is assessed in both the time and frequency domains (waveforms and the corresponding Fourier amplitude spectra), using quantitative time--frequency envelope and phase goodness-of-fit scores \citep{kristekovaTimefrequencyMisfitGoodnessoffit2009}.
\end{enumerate}

The paper is organized as follows. Section~\ref{sec:methods} introduces the methodology, from the formulation of the seismic wave propagation problem and its numerical solution with \SPEED{} (Section~\ref{sec:speed}) to the neural-operator surrogate and its training procedure (Section~\ref{subsec:no}). Building on this, Section~\ref{sec:datasets} describes the design, generation and characteristics of the four benchmark datasets used to train and test the surrogate. Section~\ref{sec:results} then provides an in-depth analysis of the surrogate performance on these benchmarks, in terms of both accuracy and computational efficiency. Finally, Section~\ref{sec:conclusions} discusses the main findings, limitations and future developments.

\section{Methods}
\label{sec:methods}
This section introduces the two main components of the proposed framework: the formulation of the seismic wave propagation problem and its numerical solution with \SPEED{}, followed by the theoretical background on neural operators and the FNO and TFNO architectures adopted for the surrogate models.

\subsection{Physics-based simulation of seismic wave propagation}
\label{sec:speed}

\subsubsection{Governing equations}

Let $\Omega\subset\mathbb{R}^3$ be a bounded computational domain with Lipschitz-continuous boundary $\partial\Omega$ and outward unit normal $\mathbf{n}$, partitioned into the top free surface $\Gamma_N$, which may include topography, and the artificial boundaries $\Gamma_{\mathrm{ABC}}$, where absorbing boundary conditions are imposed to mimic wave radiation into the unbounded exterior.
The visco-elastodynamic problem for the displacement field $\mathbf{u}(\mathbf{x},t):\Omega\times(0,T]\to\mathbb{R}^3$ reads
\begin{equation}
  \label{eq:strong}
  \begin{cases}
    \rho\,\ddot{\mathbf{u}} + 2\rho\gamma_d\,\dot{\mathbf{u}} + \rho\gamma_d^2\,\mathbf{u} - \nabla\bdot\boldsymbol{\sigma}(\mathbf{u}) = \mathbf{f}(\mathbf{x},t), & \text{in } \Omega\times(0,T], \\[4pt]
    \boldsymbol{\sigma}(\mathbf{u})\,\mathbf{n} = \mathbf{0}, & \text{on } \Gamma_N\times(0,T], \\[4pt]
    \boldsymbol{\sigma}(\mathbf{u})\,\mathbf{n} = \mathbf{g}_{\mathrm{ABC}}(\mathbf{u},\dot{\mathbf{u}},\mathbf{x},t), & \text{on } \Gamma_{\mathrm{ABC}}\times(0,T], \\[4pt]
    \mathbf{u} = \mathbf{0},\quad \dot{\mathbf{u}} = \mathbf{0}, & \text{in } \Omega,\quad t=0,
  \end{cases}
\end{equation}
where $\rho$ is the mass density, $\mathbf{f}$ is the seismic source term and $\gamma_d$ is the damping coefficient. The artificial traction $\mathbf{g}_{\mathrm{ABC}}$ follows the paraxial approximation of \citet{staceyImprovedTransparentBoundary1988}, and the medium is initially at rest. For a linear elastic material the stress tensor is
\begin{equation}
    \boldsymbol{\sigma}(\mathbf{u}) = \lambda_L\,(\nabla\bdot\mathbf{u})\,\mathbf{I} + 2\mu\,\boldsymbol{\varepsilon}(\mathbf{u}),
    \label{eq:hooke}
\end{equation}
where $\lambda_L$ and $\mu$ are the Lam\'e parameters and $\boldsymbol{\varepsilon}(\mathbf{u}) = \frac{1}{2}(\nabla\mathbf{u} + \nabla^T\mathbf{u})$ is the infinitesimal strain tensor; the P- and S-wave velocities are $v_P=\sqrt{(\lambda_L+2\mu)/\rho}$ and $v_S=\sqrt{\mu/\rho}$.

Anelastic attenuation is described by the quality factor $Q$ \citep{akiQuantitativeSeismology2009}, with amplitude decay rate $\gamma_d=\pi f/Q$ [s$^{-1}$] at frequency $f$. Following \citet{kosloffAbsorbingBoundariesWave1986}, it is introduced by adding to the right-hand side of the linear elastic momentum equation $\rho\,\ddot{\mathbf{u}} - \nabla\bdot\boldsymbol{\sigma}(\mathbf{u}) = \mathbf{f}(\mathbf{x},t)$ the two volume forces $-2\rho\gamma_d\,\dot{\mathbf{u}}$ and $-\rho\gamma_d^2\,\mathbf{u}$, with $\gamma_d$ independent of frequency. The first is a viscous force that dissipates energy, while the second is a linear restoring force that compensates the dispersion introduced by the first, so that, where $\gamma_d$ is spatially constant, all frequency components decay at the same rate without altering the wave velocities. A frequency-independent $\gamma_d$ corresponds to a quality factor that varies linearly with frequency, $Q(f)=Q_0 f/f_0$, which gives $\gamma_d=\pi f_0/Q_0$. Following a common choice in seismic applications, we set $f_0=1$~Hz and $Q_0=v_S/10$ ($v_S$ in m~s$^{-1}$). The same $\gamma_d$ acts on both P and S waves, so that $Q_P=Q_S=Q$.

\paragraph*{Kinematic source.}

The seismic source is assumed to be a double couple point source, an approximation that is considered suitable to simulate small magnitude events as the ones considered here ($\Mw\approx4.6$). It is prescribed kinematically as an equivalent body force computed from the seismic moment tensor density. Accordingly, denoting by $\mathbf{n}_F$ and $\mathbf{s}_F$ the unit normal to the fault plane and the unit slip vector, the seismic moment tensor is
\begin{equation}
\mathbf{M}(t) = M_0(t)\left(\mathbf{s}_{F}\otimes\mathbf{n}_{F} + \mathbf{n}_{F}\otimes\mathbf{s}_{F}\right),
\label{eq:moment}
\end{equation}
where $M_0(t)$ defines the source time history with total scalar seismic moment $M_0$. For a point source with nucleation point at $\mathbf{x}_\mathrm{hypo}$ the equivalent body force is then computed as follows
\begin{equation}
\mathbf{f}(\mathbf{x},t) = -\nabla\bdot\left[\mathbf{M}(t)\,\delta_\mathrm{D}\left(\mathbf{x}-\mathbf{x}_\mathrm{hypo}\right)\right],
\label{eq:body_force}
\end{equation}
with $\delta_\mathrm{D}$ the Dirac distribution. The vectors $\mathbf{n}_F$ and $\mathbf{s}_F$ are defined as a function of the prescribed focal mechanism, i.e. the strike $\varphi$, dip $\delta$ and rake $\lambda$ angles, as illustrated in Fig.~\ref{fig:geological_settings}(a).

\paragraph*{Full-order model solver: \SPEED{}.}

In this work, eq.~\eqref{eq:strong} is solved using \SPEED{} (\emph{SPectral Elements in Elastodynamics with Discontinuous Galerkin}, \url{https://speed.mox.polimi.it/}), an open-source spectral-element code for three-dimensional elastodynamics~\citep{mazzieriSPEEDSPectralElements2013, antoniettiNumericalModelingSeismic2018a} developed at Politecnico di Milano.
\SPEED{} can handle multi-scale seismic wave propagation problems, exploiting both conforming and non-conforming spectral-element discretizations, including discontinuous Galerkin formulations that enable the coupling of domains with different mesh sizes and polynomial degrees, making it particularly flexible for complex geological models.
In this work, a conforming discretization is adopted: the computational domain is partitioned into hexahedral elements that follow the free-surface topography, within which the displacement field is approximated by high-order polynomials, yielding spectral accuracy in space~\citep{faccioli2d3DElastic1997, mazzieriSPEEDSPectralElements2013}.
The resulting semi-discrete system is advanced in time using an explicit second-order leap-frog scheme~\citep{quarteroniNumericalApproximationPartial1994}. This combination of high-order spatial discretization and explicit time integration makes \SPEED{} well suited for large-scale seismic simulations in different seismotectonic contexts and for engineering applications \citep{paolucci2021bbspeedset,smerzini2023leteil,smerzini2026Turchia,paolucci2026irpinia}.

Capturing the full complexity of seismic wave propagation, however, requires sufficiently fine spatial and temporal discretizations, resulting in simulation times of several hours or days on modern high-performance computing infrastructures. Classical model reduction techniques, such as proper orthogonal decomposition (POD)-based methods, struggle in this setting due to the transport-dominated nature of wave propagation, which gives rise to slowly decaying Kolmogorov $n$-widths and prevents the construction of compact low-dimensional representations~\citep{quarteroni2016,ohlberger2016reduced,greif2019decay}. This computational burden, combined with the limitations of classical reduction approaches, motivates the adoption of deep learning surrogates, which have demonstrated the ability to handle transport-dominated phenomena and to learn complex non-linear mappings from data~\citep{fresca2021comprehensive,ContiEtAl2023}.

\subsection{Operator learning problem}
\label{subsec:no}

Within the framework of operator learning, the objective is to approximate a non-linear mapping $\mathcal{G} : \mathcal{A} \to \mathcal{U}$ between an input function space $\mathcal{A}$ and an output function space $\mathcal{U}$ using a neural network $\mathcal{G}_\phi$ with trainable parameters $\phi$~\citep{kovachki2023neuraloperator}. In this work, for a given geological and topographical configuration, the operator maps the earthquake scenario and the target time to the three-component displacement field at the ground surface,
\begin{equation}
    \mathcal{G}_\phi:\ (\mathbf{s}, t) \ \mapsto\ \mathbf{u}(\cdot,\cdot,t), \qquad
    \mathbf{s} = \left(x_\text{hypo}, y_\text{hypo}, z_\text{hypo}, \varphi, \delta, \lambda\right),
    \label{eq:operator}
\end{equation}
where $\mathbf{s}$ collects the hypocentre coordinates and the strike $\varphi$, dip $\delta$ and rake $\lambda$ angles of the focal mechanism (Section~\ref{sec:datasets}), and $\mathbf{u}(x,y,t)\in\mathbb{R}^3$ is the ground displacement on the free surface. The hypocentre coordinates define the location of the point source, while the angles $(\varphi,\delta,\lambda)$ uniquely determine the fault normal $\mathbf{n}_F$ and the slip direction $\mathbf{s}_F$ and, through eq.~\eqref{eq:moment}, the moment tensor $\mathbf{M}(t)$. Since the geology and topography are fixed within each configuration, they are not provided as inputs to the network; instead, their effect on the wavefield is learned implicitly from the training data, which makes each surrogate specific to the site on which it is trained.

The surface displacement is sampled on a uniform $H\times W$ grid in the horizontal coordinates. FNO-type architectures act on functions defined on such a grid, so the scenario parameters, which are scalars, must be turned into input fields. Following common practice, each parameter is broadcast as a constant channel over the grid and concatenated with the target time, yielding the input
\begin{equation}
    \mathbf{a}(\mathbf{s},t) = \left[\,x_\text{hypo},\ y_\text{hypo},\ z_\text{hypo},\ \varphi,\ \delta,\ \lambda,\ t\,\right] \in \mathbb{R}^{C_\mathrm{in}\times H \times W },
    \qquad C_\mathrm{in}=7,
    \label{eq:input}
\end{equation}
and the network predicts the corresponding output $\mathbf{u}(t)\in\mathbb{R}^{3\times H\times W}$. Each input channel is normalized to $[0,1]$ through min-max scaling, using the bounds of the sampling range of the corresponding parameter (Section~\ref{sec:datasets}), while the output displacement is kept in physical units. Because time enters as an input channel, the network operates on the two-dimensional surface domain only, and a single trained model can be queried at any time instant within the simulated interval, rather than returning the whole time history at once.

\subsection{Fourier neural operator (FNO)}
\label{subsec:FNO}

The FNO is a neural operator architecture that learns mappings between function spaces by parameterizing integral operators in the Fourier domain~\citep{li2020fourier}. The Fourier representation enables efficient modelling of long-range spatial dependencies and of the global interactions associated with seismic wave propagation. The FNO learns a non-linear operator through a composition of $L$ Fourier layers, preceded by a lifting operator $\mathcal{P}$ and followed by a projection operator $\mathcal{Q}$:
\begin{equation}
    \mathcal{G}_\phi = \mathcal{Q} \circ F_L \circ \cdots \circ F_1 \circ \mathcal{P}.
\end{equation}
The lifting operator $\mathcal{P}$ maps the input $\mathbf{a}$ into a higher-dimensional latent feature space with $C_\mathrm{h}$ hidden channels, while $\mathcal{Q}$ projects the final latent representation onto the three displacement components. Denoting the lifted input by $v_0=\mathcal{P}(\mathbf{a})$, the latent representation is iteratively updated through the Fourier layers:
\begin{equation}
    v_\ell = F_\ell(v_{\ell-1}) = \sigma\!\left(\mathcal{W}_\ell v_{\ell-1} + \mathcal{K}_\ell(v_{\ell-1})\right), \qquad \ell=1,\ldots,L,
\end{equation}
where $\sigma$ is a pointwise non-linear activation, $\mathcal{W}_\ell$ is a learnable linear transformation acting locally in physical space, and $\mathcal{K}_\ell$ is a nonlocal integral operator implemented in the Fourier domain. The two contributions are evaluated in parallel and combined additively before the activation, allowing the network to capture both local interactions and long-range dependencies.

The Fourier integral operator is defined as
\begin{equation}
    \mathcal{K}_\ell(v) = \mathcal{F}^{-1}\!\left(R_\ell \cdot \mathcal{F}(v)\right),
\end{equation}
where $\mathcal{F}$ and $\mathcal{F}^{-1}$ denote the Fourier and inverse Fourier transforms, and $R_\ell$ are the learnable complex spectral weights of the $\ell$-th layer. In practice, the transforms are computed via the fast Fourier transform (FFT), and only a prescribed number of modes is retained along each spatial dimension. This spectral truncation reduces both computational cost and the number of trainable parameters, while prioritizing the representation of large-scale spatial structures. The number of retained modes is thus a trade-off between computational efficiency and the ability to resolve fine-scale spatial variability of the displacement field.

The FNO requires its inputs to be defined on a Cartesian grid. This is not a restriction in the present setting, since the surface displacement is already sampled on a structured, equispaced grid in the horizontal $(x,y)$ coordinates. The main limitation lies instead in the number of trainable parameters, which is dominated by the spectral weights. In each Fourier layer, these form a complex-valued tensor of size $m\times n\times\alpha^{d-1}\times(\alpha/2+1)$, where $d$ is the spatial dimension, $\alpha$ is the number of retained Fourier modes per dimension, and $m$ and $n$ are the numbers of input and output channels, so that their number scales approximately as $\alpha^d mn/2$. With $d=2$, $\alpha=32$ and $m=n=64$, as adopted in this work, each layer contains about 2.2 million complex weights, and the four-layer FNO reaches about 9 million parameters in total.

\subsection{Tensorized Fourier neural operator (TFNO)}
\label{subsec:TFNO}

\begin{figure}
    \centering
    \includegraphics[width=0.9\linewidth]{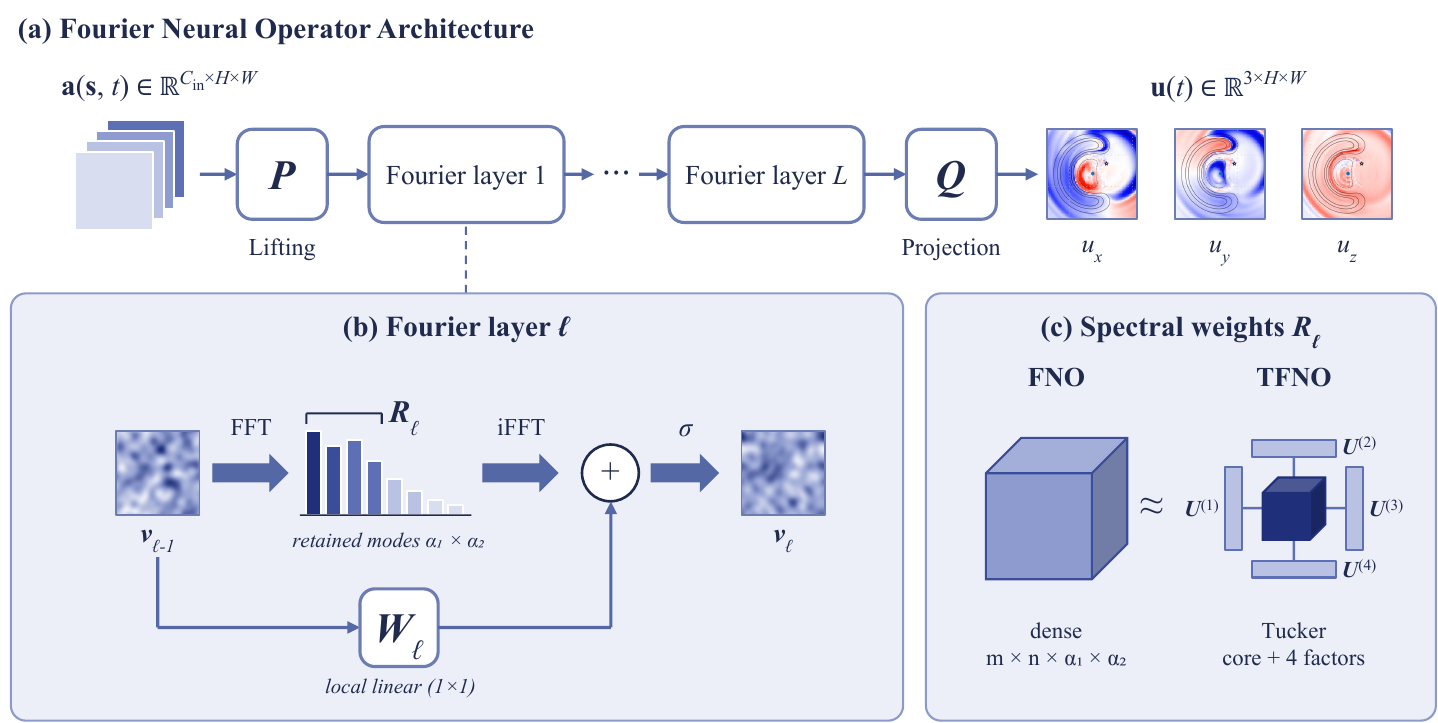}
    \caption{Architecture of the Fourier neural operator. (a) The input field $\mathbf{a}(\mathbf{s},t)$ is lifted by $\mathcal{P}$, processed by $L$ Fourier layers and projected by $\mathcal{Q}$ onto the surface displacement components $(u_x,u_y,u_z)$ at time $t$. (b) In each Fourier layer, the spectral weights $R_\ell$ act on the retained Fourier modes, and the result is added to the local linear term $\mathcal{W}_\ell$ before the activation $\sigma$. (c) The TFNO replaces the dense spectral weights of the FNO with a low-rank Tucker decomposition, substantially reducing the number of trainable parameters.}
\label{fig:tfno}
\end{figure}

The TFNO \citep{kossaifi2023multi} keeps the FNO structure unchanged and only replaces the dense spectral weights with a low-rank tensor factorization. In each Fourier layer $\ell$, the spectral weights form a complex-valued tensor $\mathcal{R}_\ell\in\mathbb{C}^{m\times n\times \alpha_1\times\alpha_2}$, spanning the input and output channels and the retained modes along the two horizontal directions. In the TFNO, each $\mathcal{R}_\ell$ is approximated through a Tucker decomposition~\citep{tucker1966some},
\begin{equation}
    \mathcal{R}_\ell \approx \mathcal{C}_\ell \times_1 \mathbf{U}_\ell^{(1)} \times_2 \mathbf{U}_\ell^{(2)} \times_3 \mathbf{U}_\ell^{(3)} \times_4 \mathbf{U}_\ell^{(4)},
    \label{eq:tucker}
\end{equation}
where $\mathcal{C}_\ell$ is a small core tensor, $\mathbf{U}_\ell^{(k)}$ are factor matrices, one for each dimension of the tensor, and $\times_k$ denotes the mode-$k$ product. The size of the core, and hence the rank of the decomposition, is controlled by a single hyperparameter, the rank ratio, defined as the number of parameters of the factorized tensor relative to the dense one. A visual illustration of the TFNO architecture is given in Fig.~\ref{fig:tfno}, where panel~(c) highlights the difference between the dense spectral weights of the FNO and their Tucker factorization.

Besides reducing the number of trainable parameters and the memory footprint, the factorization preserves the spectral convolution and the global receptive field of the FNO. Constraining the spectral weights to a low-rank structure also acts as an implicit regularization, which may improve generalization when training data are limited. Other factorizations have been proposed: for instance, the Factorized FNO (F-FNO)~\citep{tran2021factorized}, employed for seismic wave propagation by \citet{lehmann20243d,lehmann2025multiple}, separates the spectral operator along the spatial dimensions. We adopt the Tucker-based TFNO because it provides a flexible low-rank representation of the coupled spatial and channel dependencies and, since it shares the same backbone as the FNO, it allows a direct comparison in which the factorization of the spectral weights is the only architectural difference. For further details on the formulation and implementation, we refer the reader to \citet{kossaifi2023multi} and \citet{duruisseaux2025guide}.

\subsection{Model configurations and training procedure}
\label{subsec:hyper}

The TFNO consists of $L=4$ Fourier layers with $C_\mathrm{h}=64$ hidden channels, retaining $(32,32)$ Fourier modes along the two horizontal directions of the $64\times64$ surface grid. The spectral weights are factorized with a Tucker rank ratio of 0.1, resulting in approximately $1\times10^6$ trainable parameters.
The model is trained for 500 epochs with a batch size of 48, using the AdamW optimizer with an initial learning rate of $10^{-3}$, a weight decay of $10^{-6}$ and the mean squared error (MSE) as loss function. The learning rate is halved whenever the validation loss does not improve for 25 consecutive epochs (\texttt{ReduceLROnPlateau} scheduler). A comparison with the standard FNO is presented in Section~\ref{sec:comparison}.

\begin{figure}
    \centering
\includegraphics[width=\textwidth, height=0.7\textheight, keepaspectratio]{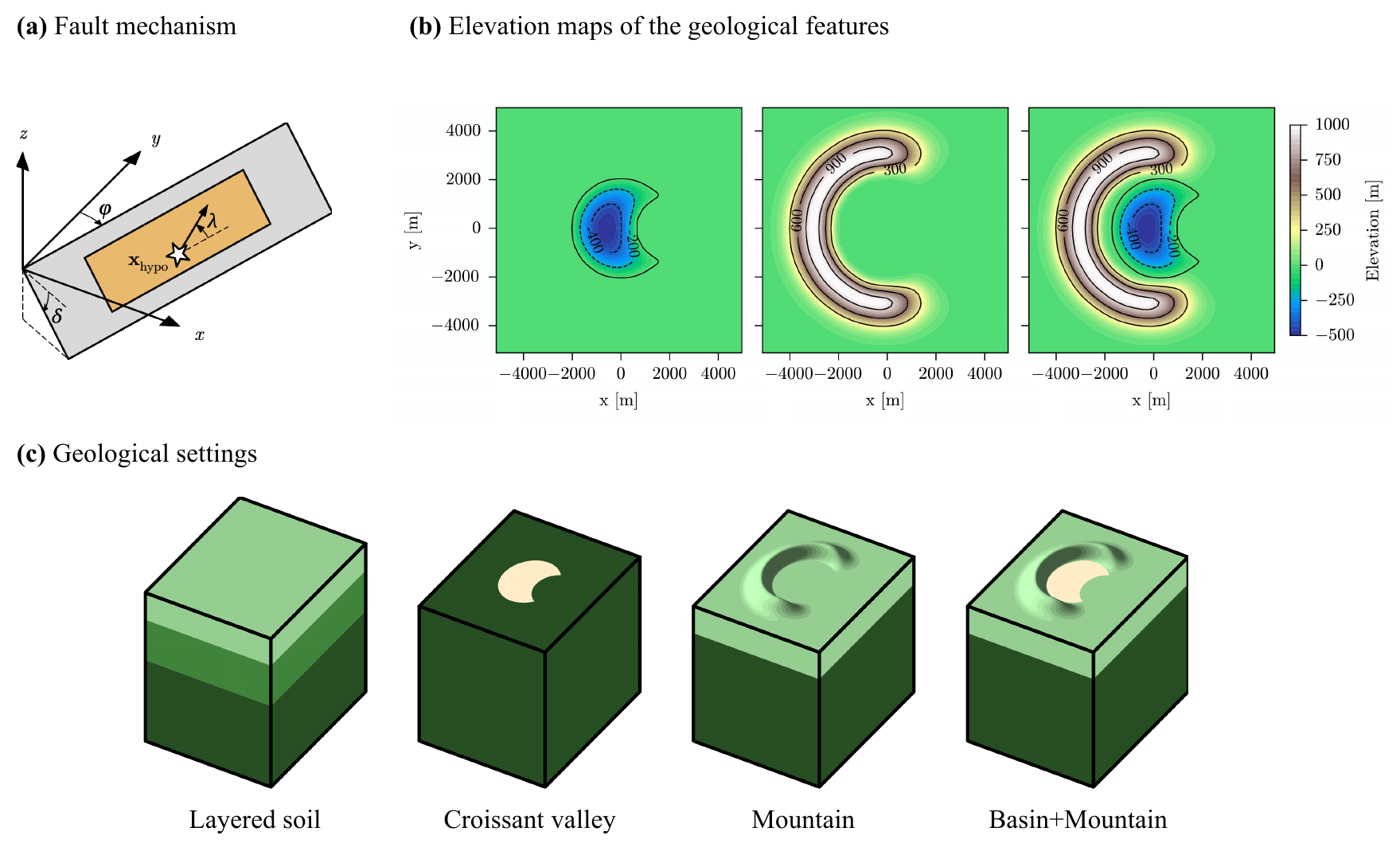}
\caption{Source and geological configurations of the benchmark dataset.  (a) Fault geometry: the fault plane is defined by its strike $\varphi$, dip $\delta$ and rake $\lambda$, and rupture nucleates at the hypocentre $\mathbf{x}_{\mathrm{hypo}}$. (b) Elevation maps of the geological features over the surface domain: sedimentary basin (left), mountain (centre), and mountain with basin (right). (c) The four geological settings considered: flat layered half-space, basin, mountain, and mountain with basin.}
  \label{fig:geological_settings}
\end{figure}

\section{Benchmarks and training datasets}
\label{sec:datasets}

\subsection{Benchmarks set-up}
\label{subsec:benchmarks}

To systematically investigate how the surrogate performs in different geological and topographic settings, we develop four benchmark datasets of seismic wave propagation problems. The benchmarks cover site conditions of progressively increasing complexity, from 1D to 3D: a horizontally layered soil, an alluvial basin of canonical shape, known as the Croissant valley \citep{sanchez1995seismic}, a mountain ridge (Appendix~\ref{app:mountain}), and a combined configuration in which the ridge extends along most of the basin rim. The four configurations are illustrated in Fig.~\ref{fig:geological_settings}(b) and (c), and their material properties are reported in Table~\ref{tab:material_properties}. These configurations are designed to represent key features of local site response, specifically 3D subsoil and topography structures, which are known to affect considerably the ground shaking.
To our knowledge, apart from the application to the 3D velocity model of the San Francisco Bay Area \citep{shiLargeScale3DGroundMotion2026}, such features, topography in particular, have so far been explored only to a limited extent in the benchmarks used to develop data-driven surrogate models for ground shaking prediction.

\begin{table}
        \centering
        \caption{Material properties of the benchmark configurations. Layer thicknesses are measured from the flat portion of the free surface. $^*$Maximum basin depth is 500~m.}
        \label{tab:material_properties}
    \begin{tabular}{llrrrrr}
        \toprule
        Geology & Layer & Thickness [m] & $\rho$ [kg~m$^{-3}$]
        & $v_S$ [m~s$^{-1}$] & $v_P$ [m~s$^{-1}$] & $Q$ \\
        \midrule
        \multirow{3}{*}{(a) Layered soil}
        & 1 & 660   & 2000 & 600  & 1000 & 60  \\
        & 2 & 2310  & 2000 & 1300 & 2200 & 130 \\
        & 3 & 13860 & 2000 & 3000 & 5100 & 300 \\[4pt]
        \multirow{2}{*}{(b) Croissant valley}
        & Basin & 500$^*$  & 2000 & 500  & 850 & 50  \\
        & 1     & 15960  & 2500 & 2000 & 3400 & 200 \\[4pt]
        \multirow{2}{*}{(c) Mountain topography}
        & 1 & 1920   & 2000 & 1000  & 1700 & 100  \\
        & 2 & 14300   & 2500 & 2000  & 3400 & 200 \\[4pt]
        \multirow{3}{*}{(d) Basin$+$Mountain}
        & Basin & $500^*$  & 2000 & 500  & 850 & 50  \\
        & 1 & 1920  & 2000 & 1000  & 1700 & 100 \\
        & 2 & 14300 & 2500 & 2000  & 3400 & 200 \\
        \bottomrule
    \end{tabular}
\end{table}

\begin{table}
    \centering
    \small
    \setlength{\tabcolsep}{4pt}
    \caption{Numerical settings and computational costs of the \SPEED{} simulations, run on cluster nodes equipped with two Intel Xeon Gold 5520 CPUs (28 cores each, 56 cores per node). Wall-clock times are per simulation; processes are given as nodes $\times$ cores.}
    \label{tab:speed_settings}

    \begin{tabular}{lrrrrrr}
        \toprule
        Configuration
        & Domain $\Omega$ [km]
        & Time $T$ [s]
        & $\Delta x_{\mathrm{min}}$ [m]
        & Nodes
        & Wall time [min]
        & Processes\\
        \midrule
        Layered soil
        & $18 \times 18 \times 17$
        & $[0,15]$ & 110  & $\sim$14\,M & $\sim 40$ & 1 $\times$ 56 \\
        Croissant valley
        & $34 \times 34 \times 16$
        & $[0,15]$ & 160  & $\sim$5\,M &  $\sim 20$ & 1 $\times$ 56\\
        Mountain topography
        & $34 \times 34 \times 16$
        & $[0,15]$ & 160  & $\sim$37\,M &$\sim 45$ & 2 $\times$ 56\\
        Basin$+$Mountain
        & $34 \times 34 \times 16$
        & $[0,15]$ & 160  & $\sim$37\,M &$\sim 45$  & 2 $\times$ 56\\
        \bottomrule
    \end{tabular}
\end{table}

\subsection{Datasets generation: full-order numerical simulations by \SPEED}
\label{subsec:dataset_composition}

The training dataset is generated by full-order numerical simulations using the code \SPEED{}, which solves the three-dimensional elastodynamic equations in heterogeneous media as described in Section~\ref{sec:speed}. The computational domains are sized to be sufficiently large to prevent reflections from the absorbing boundaries from contaminating the wavefield in the region of interest. Spectral-element basis functions of polynomial degree~4 are adopted, with time step $\Delta t = 0.001$~s. The numerical meshes are designed to resolve frequencies up to approximately 3~Hz. All numerical results are low-pass filtered with a fourth-order Butterworth filter with cutoff frequency $f_{\mathrm{cut}}=4$~Hz, applied forwards and backwards to obtain a zero-phase response. The cutoff is set above 3~Hz, at 4~Hz, to preserve the resolved band (amplitude reduction about 9 per cent at 3~Hz). The main computational features of the \SPEED{} full-order numerical simulations are summarized in Table~\ref{tab:speed_settings}.

For each benchmark configuration, 600 simulations are generated via Latin hypercube sampling (LHS) of the seismic source parameters, ensuring uniform coverage of the prescribed parameter ranges reported in Table~\ref{tab:dataset}. The fault orientation is sampled uniformly across all configurations, with strike $\varphi \in [0^\circ, 180^\circ]$, dip $\delta \in [40^\circ, 80^\circ]$, and rake $\lambda \in [45^\circ, 135^\circ]$, while the hypocentre location is drawn from configuration-specific ranges to reflect the different spatial extents of the benchmark domains. The resulting simulations are split into 500 training, 50 validation, and 50 test samples. To assemble the dataset, the surface displacement field from each \SPEED{} simulation is extracted at a uniform $64 \times 64$ spatial grid and subsampled in time at $\Delta t = 0.05$~s. The spatial extent and temporal duration of the extracted datasets are reported in Table~\ref{tab:dataset}.
The spacing $\Delta x$ of the extraction grid, equal to 110~m for the Layered soil and 160~m for the other configurations, limits the frequency content that the extracted fields can represent. Based on the Nyquist sampling criterion, the grid spacing of the extracted surface fields limits the minimum resolvable wavelength to twice the spacing. For the Layered soil ($v_S = 600$~m~s$^{-1}$), $f_\mathrm{max} \approx 2.7$~Hz, slightly below the 3~Hz resolved by the full-order model. With the 160~m spacing, $f_\mathrm{max}$ is approximately 1.5~Hz in the soft basin infill ($v_S = 500$~m~s$^{-1}$), 3~Hz on the outcropping layer of the Mountain topography and Basin$+$Mountain configurations ($v_S = 1000$~m~s$^{-1}$), and 6~Hz on the outcropping rock of the Croissant valley ($v_S = 2000$~m~s$^{-1}$), i.e. above the frequency resolution of the full-order model (Table~\ref{tab:material_properties}).

\begin{table}
    \centering
    \small
    \caption{Parameter ranges for Latin hypercube sampling of the seismic source location $\mathbf{x}_\mathrm{hypo}$, and spatial and temporal extents of the extracted surface displacement datasets for each benchmark configuration.}
    \label{tab:dataset}
    \begin{tabular}{lrrrr}
            \toprule
            Configuration
                & $x_{\mathrm{hypo}}, y_{\mathrm{hypo}}$ [m]
                & $z_{\mathrm{hypo}}$ [m]
                & Surface domain [m]
                & $T$ [s] \\
            \midrule
            Layered soil
                & $[-3520,3410]$  & $[-12000,-6000]$
                & $[-3520,3410]^2$  & $[2.0,10.0]$ \\
            Croissant valley
                & $[-3000,3000]$  & $[-9000,-6000]$
                & $[-5120,4960]^2$  & $[1.5,12.5]$ \\
            Mountain topography
                & $[-3000,3000]$  & $[-9000,-6000]$
                & $[-5120,4960]^2$  & $[1.5,12.5]$ \\
            Basin$+$Mountain
                & $[-3000,3000]$  & $[-9000,-6000]$
                & $[-5120,4960]^2$  & $[1.5,12.5]$ \\
            \bottomrule
        \end{tabular}
\end{table}

\section{Results}
\label{sec:results}

The performance of TFNO is evaluated on the 50 test scenarios of each benchmark configuration, none of which was seen during training or model selection. The assessment proceeds from the qualitative to the quantitative: Section~\ref{sec:results_overview} compares predicted (TFNO) and reference (\SPEED{}) wavefields for the scenario with the median goodness-of-fit (GOF) score in each configuration, presenting representative snapshots, cross-sections of the ground shaking, and waveforms and corresponding Fourier spectra at selected sites; Section~\ref{sec:results_combined} provides a more detailed view of the results, focusing on the combined Basin$+$Mountain benchmark, which features the richest wave phenomena in terms of complex site response; Section~\ref{sec:results_metrics} summarizes accuracy over the entire test sets through quantitative time--frequency GOF scores; Section~\ref{sec:comparison} compares TFNO with the standard FNO, showing that the former achieves the same accuracy with almost one order of magnitude fewer trainable parameters; and Section~\ref{sec:results_cost} discusses the computational cost of the surrogate relative to the full-order simulations, including an ablation study on the number of training simulations required to obtain accurate predictions.

\subsection{Ground shaking prediction across benchmark configurations}
\label{sec:results_overview}

\begin{figure}
    \centering
    \includegraphics[width=0.8\linewidth]{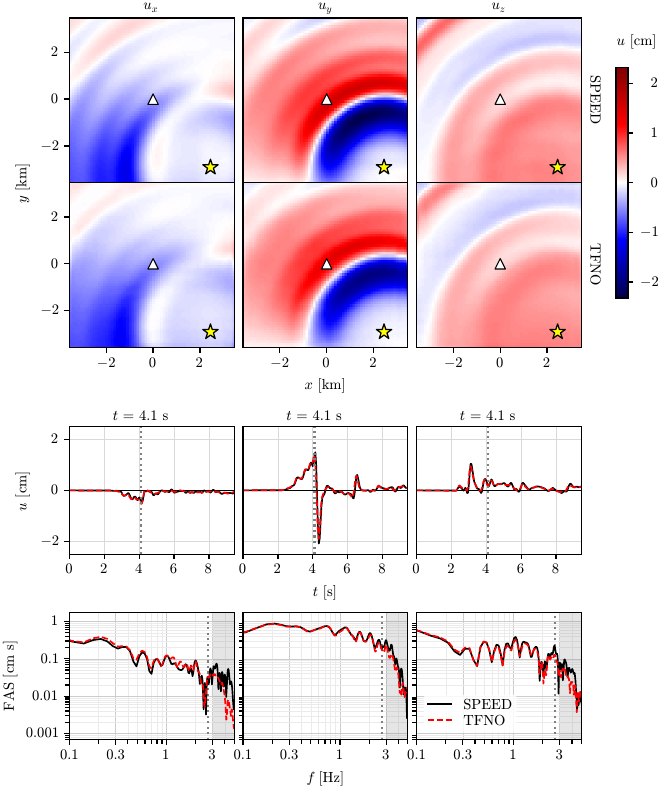}
    \caption{Layered soil --- representative test scenario $\mathbf{s} = (x_\text{hypo} = 2.45$~km, $y_\text{hypo} = -2.91$~km, $z_\text{hypo} = -6.86$~km; $\varphi = 88.9^\circ$, $\delta = 51.7^\circ$, $\lambda = 114.9^\circ)$. The yellow star indicates the surface projection of the hypocentre, i.e.\ the epicentre. From top to bottom: snapshots of the three-component surface displacement field, $u_x$, $u_y$, and $u_z$, at the selected time instant, \SPEED{} reference on the top row and TFNO prediction on the bottom row; displacement time histories and corresponding Fourier Amplitude Spectra (FAS) at the central receiver (denoted by the triangle), for each component. \SPEED{} reference in black, TFNO prediction in dashed red. The grey band in the FAS denotes the maximum frequency propagated by the reference numerical solution (approx.\ 3~Hz), whereas the dotted line is the frequency up to which the subsampling is reliable due to spatial aliasing (approx.\ 2.7~Hz).}
    \label{fig:stratified_results}
\end{figure}

\begin{figure}
    \centering
    \includegraphics[width=0.8\linewidth]{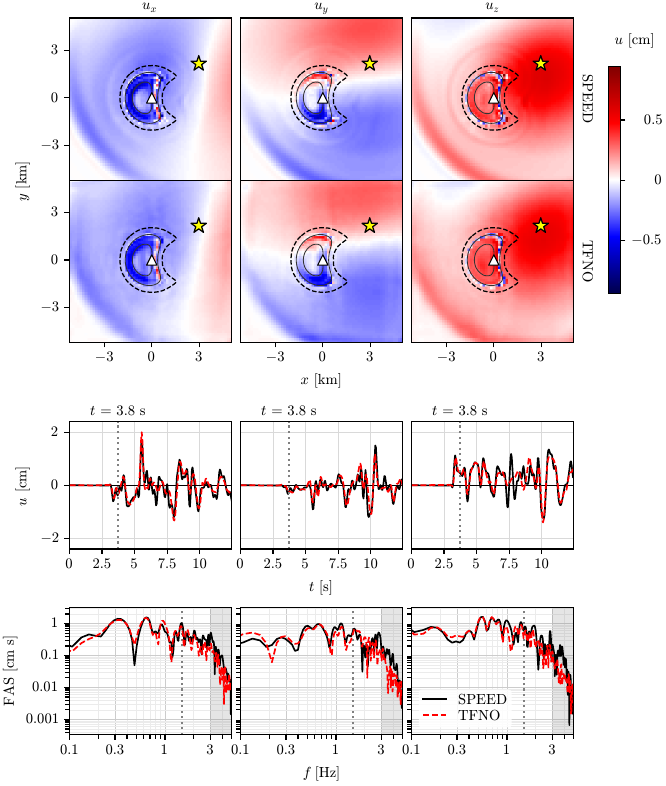}
    \caption{Croissant valley --- representative test scenario $\mathbf{s} = (x_\text{hypo} = 2.96$~km, $y_\text{hypo} = 2.16$~km, $z_\text{hypo} = -8.88$~km; $\varphi = 65.2^\circ$, $\delta = 57.5^\circ$, $\lambda = 93.8^\circ)$. The yellow star indicates the surface projection of the hypocentre, i.e.\ the epicentre. From top to bottom: snapshots of the three-component surface displacement field, $u_x$, $u_y$, and $u_z$, at the selected time instant, \SPEED{} reference on the top row and TFNO prediction on the bottom row; displacement time histories and corresponding Fourier Amplitude Spectra (FAS) at the central receiver (denoted by the triangle), for each component. \SPEED{} reference in black, TFNO prediction in dashed red. The grey band in the FAS denotes the maximum frequency propagated by the reference numerical solution (approx.\ 3~Hz), whereas the dotted line is the frequency up to which the subsampling is reliable due to spatial aliasing (approx.\ 1.5~Hz).}
    \label{fig:croissant_results}
\end{figure}

\begin{figure}
    \centering
    \includegraphics[width=0.8\linewidth]{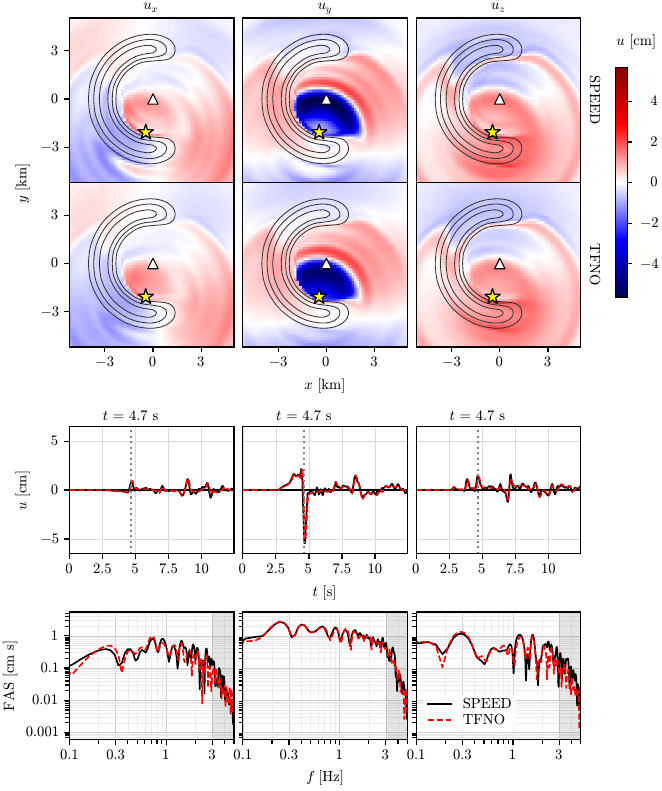}
    \caption{Mountain topography --- representative test scenario $\mathbf{s} = (x_\text{hypo} = -0.45$~km, $y_\text{hypo} = -2.07$~km, $z_\text{hypo} = -6.66$~km; $\varphi = 80.4^\circ$, $\delta = 65.5^\circ$, $\lambda = 71.9^\circ)$. The yellow star indicates the surface projection of the hypocentre, i.e.\ the epicentre. From top to bottom: snapshots of the three-component surface displacement field, $u_x$, $u_y$, and $u_z$, at the selected time instant, \SPEED{} reference on the top row and TFNO prediction on the bottom row; displacement time histories and corresponding Fourier Amplitude Spectra (FAS) at the central receiver (denoted by the triangle), for each component. \SPEED{} reference in black, TFNO prediction in dashed red. The grey band in the FAS denotes the maximum frequency propagated by the reference numerical solution (approx.\ 3~Hz).}
    \label{fig:mountain_results}
\end{figure}

\begin{figure}
    \centering
    \includegraphics[width=0.8\linewidth]{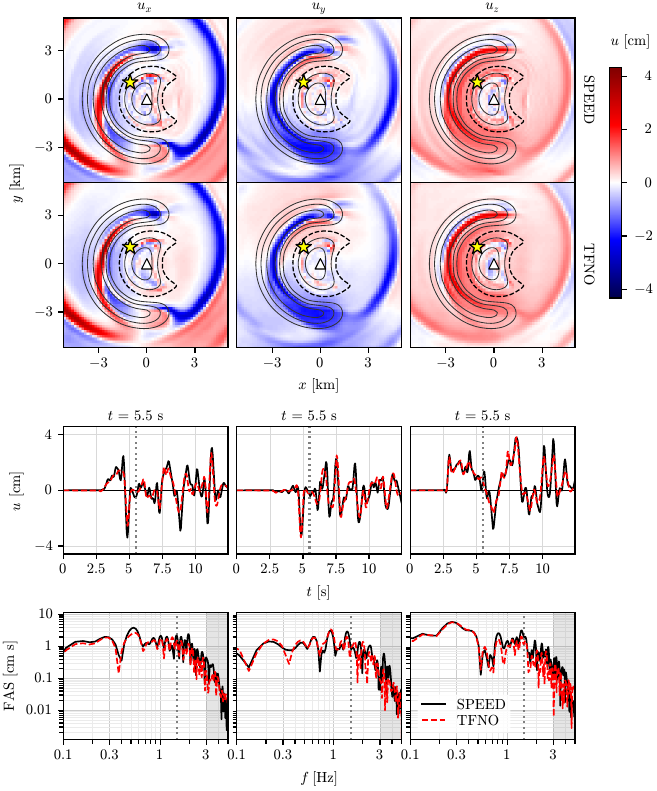}
    \caption{Combined Basin$+$Mountain --- representative test scenario $\mathbf{s} = (x_\text{hypo} = -1.04$~km, $y_\text{hypo} = 1.04$~km, $z_\text{hypo} = -6.14$~km; $\varphi = 145.7^\circ$, $\delta = 53.7^\circ$, $\lambda = 51.3^\circ)$. The yellow star indicates the surface projection of the hypocentre, i.e.\ the epicentre. From top to bottom: snapshots of the three-component surface displacement field, $u_x$, $u_y$, and $u_z$, at the selected time instant, \SPEED{} reference on the top row and TFNO prediction on the bottom row; displacement time histories and corresponding Fourier Amplitude Spectra (FAS) at the central receiver (denoted by the triangle), for each component. \SPEED{} reference in black, TFNO prediction in dashed red. The grey band in the FAS denotes the maximum frequency propagated by the reference numerical solution (approx.\ 3~Hz), whereas the dotted line is the frequency up to which the subsampling is reliable due to spatial aliasing (approx.\ 1.5~Hz).}
    \label{fig:combined_results}
\end{figure}

Figs~\ref{fig:stratified_results}--\ref{fig:combined_results} compare, for each configuration, the snapshots of the predicted and reference surface displacement fields at a selected time instant, together with the displacement time histories and Fourier amplitude spectra (FAS) at the central receiver (denoted by the triangle). For each configuration, the scenario shown is the one with the median GOF score over the test set, so that it illustrates typical rather than best-case performance. The three components $u_x$, $u_y$ and $u_z$ are shown side by side, with the \SPEED{} reference in the top row and the TFNO prediction in the bottom row. The grey band in the FAS panels marks the frequency resolution limit of the \SPEED{} model (approximately $3$~Hz, see Section~\ref{subsec:dataset_composition}), above which the reference solution is not guaranteed to be accurate due to mesh discretization constraints; discrepancies in this range should therefore be interpreted with care.

In the Layered soil configuration (Fig.~\ref{fig:stratified_results}), the wavefield is dominated by the radiation pattern of the double-couple source and, because of the laterally homogeneous site conditions, 1D soil resonance governs the site response locally. This is the simplest case, and the prediction matches with excellent fit the reference solution both in space and time domain at the selected receiver: arrival time, polarity and amplitude of the main pulse are reproduced, and the FAS agree over the whole resolved band.

\begin{figure}
    \centering
    \begin{subfigure}{0.49\textwidth}
        \centering
        \includegraphics[height=0.25\textheight]{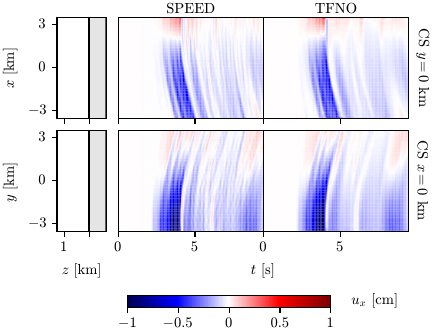}
        \caption{Layered soil}
        \label{fig:combined_xsec_x_stratified}
    \end{subfigure}
    \hfill
    \begin{subfigure}[b]{0.49\textwidth}
        \centering
        \includegraphics[height=0.25\textheight]{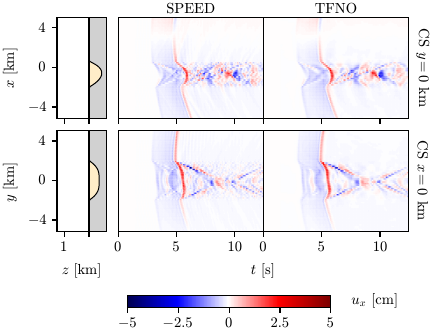}
        \caption{Croissant valley}
        \label{fig:combined_xsec_x_croissant}
    \end{subfigure}
    \vspace{0.5em}
    \begin{subfigure}{0.49\textwidth}
        \centering
        \includegraphics[height=0.25\textheight]{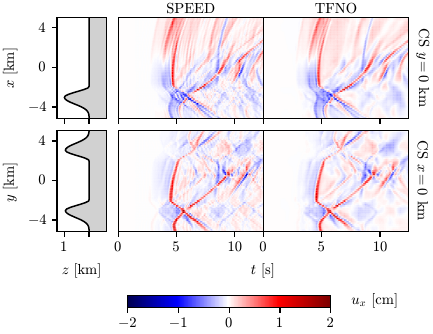}
        \caption{Mountain topography}
        \label{fig:combined_xsec_x_mountain}
    \end{subfigure}
    \hfill
    \begin{subfigure}[b]{0.49\textwidth}
        \centering
        \includegraphics[height=0.25\textheight]{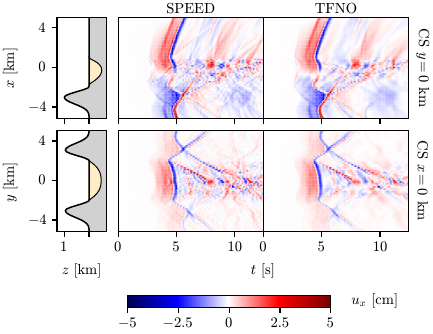}
        \caption{Combined Basin$+$Mountain}
        \label{fig:combined_xsec_x_complete}
    \end{subfigure}
    \caption{Spatiotemporal distribution of the $u_x$ component for each benchmark: (a) Layered soil, (b) Croissant valley, (c) Mountain topography, and (d) Combined Basin$+$Mountain. Each panel shows the seismograms along two orthogonal cross-sections: the cross-section at $y = 0$ (top) and the cross-section at $x = 0$ (bottom). The horizontal axis represents time and the vertical axis the position along the profile. \SPEED{} reference on the left, TFNO prediction on the right.}
    \label{fig:combined_xsec_x}
\end{figure}

\begin{figure}
    \centering
    \includegraphics[width=0.7\linewidth]{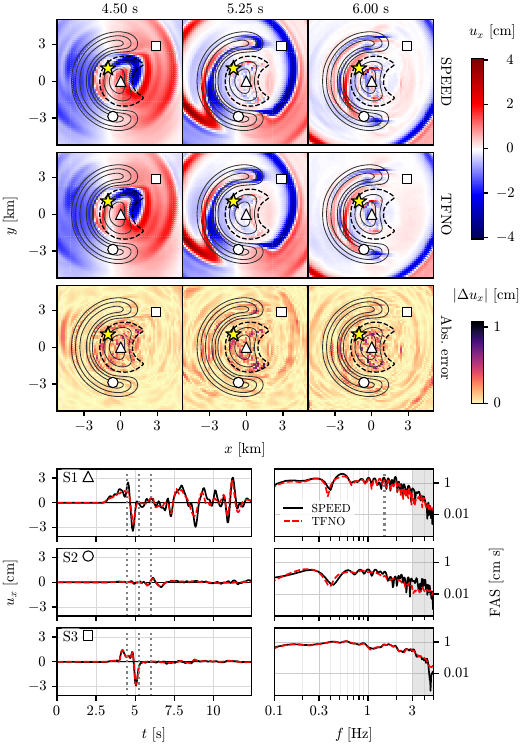}
    \caption{Combined Basin$+$Mountain --- in-depth temporal analysis of the scenario in Fig.~\ref{fig:combined_results}. From top to bottom: snapshots of the $u_x$ component at three successive time instants near the first peak, showing the \SPEED{} reference, the TFNO prediction and the absolute error; displacement time histories and Fourier amplitude spectra at three receivers marked on the field --- S1 at the centre of the basin, S2 on the ridge crest, and S3 in a flat reference area. \SPEED{} reference in black, TFNO prediction in dashed red.}
    \label{fig:combined_x_time}
\end{figure}

\begin{figure}
    \centering
    \includegraphics{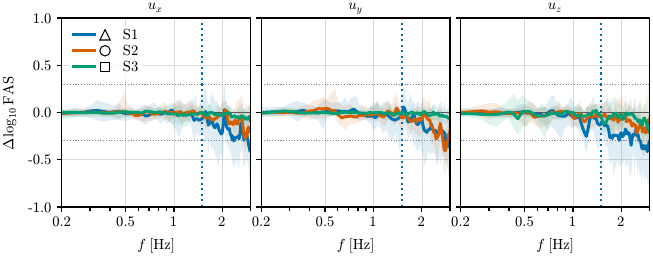}
    \caption{Combined Basin$+$Mountain: median Fourier amplitude spectrum (FAS) residuals, with 16th--84th percentile bands, at the three receivers in Fig.~\ref{fig:combined_x_time}. S1 is in the basin, S2 is on the ridge crest, and S3 is on a flat area. Values of $\Delta\log_{10}\mathrm{FAS}=\pm1$ indicate a tenfold difference; horizontal dotted lines at $\Delta\log_{10}\mathrm{FAS}\approx\pm0.3$ indicate a factor of two. The vertical dotted line is the frequency up to which the subsampling in S1 is reliable due to spatial aliasing (approx.\ 1.5~Hz).}
    \label{fig:residuals_log10}
\end{figure}

In the Croissant valley configuration (Fig.~\ref{fig:croissant_results}), the influence of the alluvial basin on the seismic wavefield is apparent: waves are trapped and amplified within the low-velocity basin infill owing to the strong impedance contrast with the surrounding rock ($v_S = 500$~m~s$^{-1}$ against 2000~m~s$^{-1}$, Table~\ref{tab:material_properties}), giving rise to longer durations, a richer coda, and a more complex frequency content compared with the stratified case. These effects, associated with multiple reflections at basin boundaries and the generation of surface waves at basin edges, are qualitatively well captured by TFNO. Some small-scale features within the basin are reproduced less accurately, and peak amplitudes tend to be slightly underestimated, while the phase is generally well predicted, particularly during the most intense phase of shaking. It should be noted that, as discussed in Section~\ref{subsec:dataset_composition}, the accuracy of the surrogate inside the basin is expected to deteriorate above about 1.5~Hz owing to the spatial sampling of the surface grid.

Referring to the mountain case (Fig.~\ref{fig:mountain_results}), TFNO can reproduce the wave focusing and scattering effects produced near the ridge crest and around its flanks.
The Basin$+$Mountain configuration (Fig.~\ref{fig:combined_results}) is the most complex case owing to the coupling of both basin and topography effects with the spherical wavefront from the point source. As noted previously for the Croissant valley (Fig.~\ref{fig:croissant_results}), the soft basin infill traps energy and prolongs ground shaking: the central receiver, located inside the basin, shows a long coda after the direct arrival. The predicted signal is in phase with the reference, the first arrivals and associated peak values are reproduced with satisfactory accuracy, but some late arrivals affecting the coda of the signal tend to be underestimated. The comparison of the FAS reveals a systematic underestimation above $\approx 1.5$~Hz, corresponding to the frequency limit of the surrogate model for wave propagation in the softer soils.

Fig.~\ref{fig:combined_xsec_x} complements the snapshots of previous figures by displaying the horizontal displacement $u_x$ as a function of time for a series of receivers placed along two orthogonal representative cross-sections of the models. The two cross-sections are along the vertical axis at $x = 0$~m and along the horizontal axis at $y = 0$~m. In the Layered soil case the main arrival is almost simultaneous along the profile, as expected for a relatively deep source with nearly vertical incidence close to the ground surface and 1D stratigraphy. In the configurations with topography, the ridge acts as a secondary source of scattered waves, visible as V-shaped patterns that originate at the ridge positions and propagate in both directions along the profile. In the Croissant valley and Basin$+$Mountain cases, the waves reverberating within the basin because of the lateral contrast are evident. TFNO successfully reproduces the dominant wave propagation phenomena, including complex basin and topography effects, although some discrepancies are found mainly in the late arrivals. The predicted wavefield tends to appear smoother than the reference, reflecting a general tendency of the model to capture the large-scale spatio-temporal structure of the ground motion while under-representing small-scale, higher-frequency details of the wavefield, also because of the more limited frequency resolution of the surrogate in the softer soils.

\begin{figure}
    \centering
    \includegraphics[width=\linewidth]{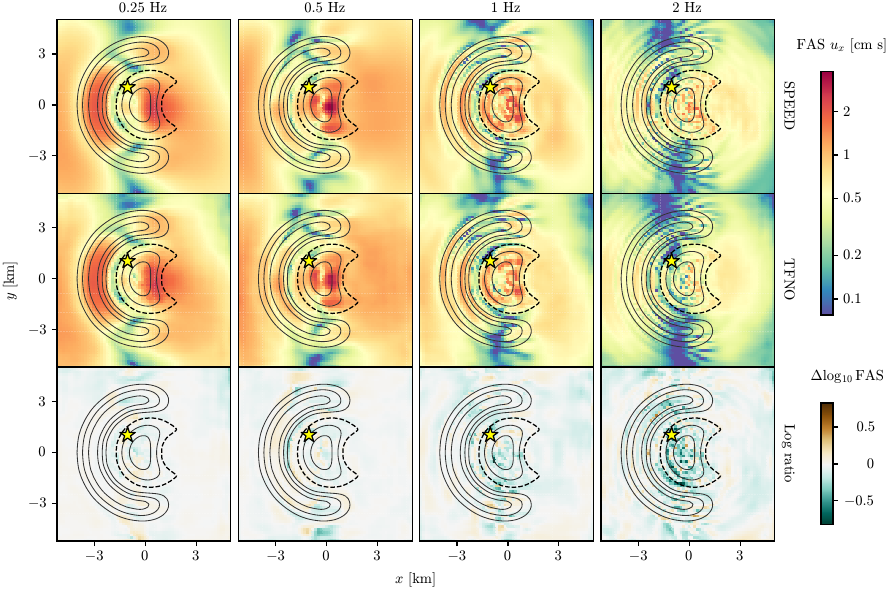}
    \caption{Spatial distribution of the Fourier amplitude spectra (FAS) of the $u_x$ component in four narrow frequency bands ($\pm0.1$~Hz) centred at 0.25, 0.5, 1, and 2~Hz. From top to bottom: \SPEED{} reference FAS, TFNO predicted FAS, and log ratios $\Delta\log_{10}\mathrm{FAS}$.}
    \label{fig:combined_FAS_X}
\end{figure}

\begin{figure}
    \centering
    \includegraphics[width=0.8\linewidth]{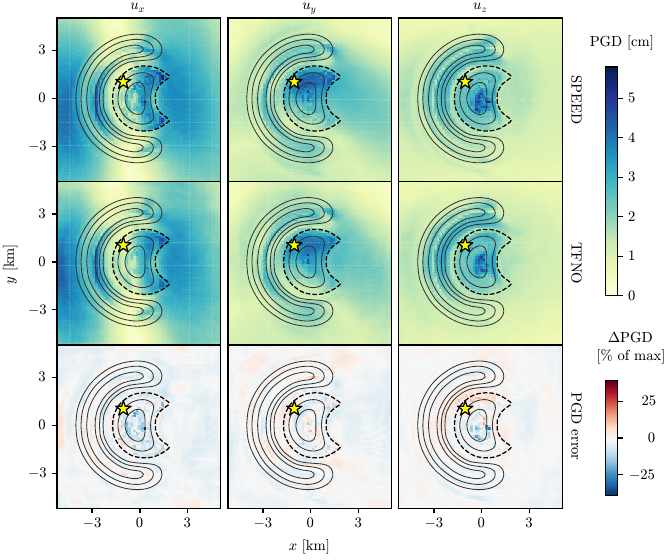}
    \caption{Spatial distribution of the peak ground displacement
    (PGD) for the three components $u_x$, $u_y$, and $u_z$. From top to bottom: \SPEED{} reference PGD, TFNO predicted PGD, and signed error $\Delta\text{PGD}$ expressed as a percentage of the maximum \SPEED{} PGD over the domain and all three components, with positive values indicating an overestimation by TFNO.}
    \label{fig:combined_pgd3d}
\end{figure}

\subsection{In-depth analysis: combined Basin+Mountain configuration}
\label{sec:results_combined}

This section focuses on the combined Basin$+$Mountain configuration to provide a more detailed assessment of the seismic wavefields predicted by the TFNO surrogate in both the time and frequency domains and for selected ground-motion intensity measures.

Fig.~\ref{fig:combined_x_time} shows, in the upper panels, the spatial wavefield of the horizontal displacement $u_x$ at a sequence of time instants close to the most intense phase of motion and, in the lower panels, the complete response at three receivers in both the time and frequency domains. The snapshots show that TFNO correctly captures the propagation of the wavefront across the basin and the onset of basin amplification, while some discrepancies emerge in resolving the shortest wavelengths and the late-time coda of the signal.
The lower panels report the time histories and the corresponding FAS at three receivers representative of different site conditions: S1 at the centre of the basin, S2 on the ridge crest, and S3 in a flat area. At S2 and S3, the surrogate prediction closely follows the reference in both the time and frequency domains. At S1, the direct arrival and the overall duration of shaking are well captured, but the coda is partially smoothed and the FAS is underestimated above 1.5~Hz. The site where the wavefield is most complex, the basin, is therefore also the site where the surrogate is least accurate. It should be noted that, in addition to the grid sampling limit, the strong impedance contrast between the soft sediments in the basin and the outcropping bedrock further complicates the prediction of local site effects.

This is confirmed by the FAS residuals shown in Fig.~\ref{fig:residuals_log10}, computed at the same three receivers as logarithmic ratio between the TFNO predictions and the \SPEED{} reference results, i.e. $\Delta\log_{10}\mathrm{FAS} = \log_{10}(\mathrm{FAS}_{\mathrm{TFNO}}/\mathrm{FAS}_{\mathrm{SPEED}})$. The median residuals and the 16th–84th percentile intervals calculated over the entire test set of 50 simulations are shown as a function of frequency. At the receivers outside the basin, the surrogate performs very well: the residuals remain close to zero over most of the resolved frequency band, with only a mild decay at the highest frequencies, and stay within a factor of two throughout. At S1, in the centre of the basin, the residuals are small at low frequencies but start to deviate from about 1--1.5~Hz, where the predicted spectrum progressively underestimates the reference, consistently with the observations of Section~\ref{sec:results_overview}.

The spatial distribution of frequency content is investigated in  Fig.~\ref{fig:combined_FAS_X}.
At each surface grid point, the FAS of $u_x$ is computed and averaged over a narrow frequency band ($\pm0.1$~Hz) centred at 0.25, 0.5, 1, and 2~Hz (upper panels, for \SPEED{} and TFNO), and the corresponding logarithmic residual between TFNO and \SPEED{}, $\Delta\log_{10}\mathrm{FAS}$, is calculated (lower panels).
At 0.25~Hz and 0.5~Hz, the log ratio is close to zero almost everywhere: the network reproduces both the strong amplification at the basin centre and the low-amplitude band that crosses the domain east of the basin, which corresponds to a nodal direction of the source radiation pattern. The largest deviations at these frequencies are located precisely along this nodal band, where the reference amplitude is small and the log ratio is most sensitive. At 1 and 2~Hz, errors increase and spread to the basin interior and the flanks of the ridge, where the shortest wavelengths and the sharpest spatial gradients occur; they are predominantly negative, i.e.\ the prediction underestimates the high-frequency amplitudes. This is consistent with the spectral bias of neural networks~\citep{xu2025overview}.

The peak ground displacement, $\text{PGD}$, is mapped for each component in Fig.~\ref{fig:combined_pgd3d}, with errors expressed as a signed percentage of the maximum \SPEED{} PGD over the domain and all components. The spatial pattern of peak amplitudes, including the maxima inside the basin and the directivity of the radiation pattern, is well reproduced. The error maps, however, are not uniform. Inside the basin, where the largest PGD values occur, TFNO underestimates the peaks of both horizontal and vertical components by up to about 30--35 per cent of the maximum PGD at isolated grid points, and the predicted field shows grid-scale fluctuations. As discussed previously, these errors may partly reflect the coarse spatial resolution of the $64\times64$ extraction grid: at this discretization, sharp features such as basin-edge reflections or steep impedance-contrast gradients are represented by only a few grid points, limiting the ability of the surrogate to resolve them accurately. Outside the basin, the errors are generally below 5 per cent, and locally reach about 10 per cent, for all three components. From an engineering perspective, the underestimation of peak motion in the basin, where the shaking is expected to be strongest, is the main limitation of the current model. This is consistent with the spectral bias of neural networks and the truncation of high-wavenumber modes in FNO, and could be mitigated by refining the grid and improving the surrogate modelling approach.

\subsection{Quantitative goodness-of-fit scores}
\label{sec:results_metrics}

To quantify accuracy over the entire test sets, we adopt the time--frequency envelope (EG) and phase (PG) goodness-of-fit criteria proposed by \citet{kristekovaTimefrequencyMisfitGoodnessoffit2009}. Both are computed from the continuous wavelet transforms of the reference and predicted signals, which allows amplitude discrepancies (EG) to be separated from phase and arrival-time discrepancies (PG). The scores range from 0 to 10, with 10 corresponding to a perfect fit; following the classification of \citet{kristekovaTimefrequencyMisfitGoodnessoffit2009}, values in $[8, 10]$ are classified as excellent, $[6, 8)$ as good, and $[4, 6)$ as fair.

\begin{figure}
    \centering
    \includegraphics{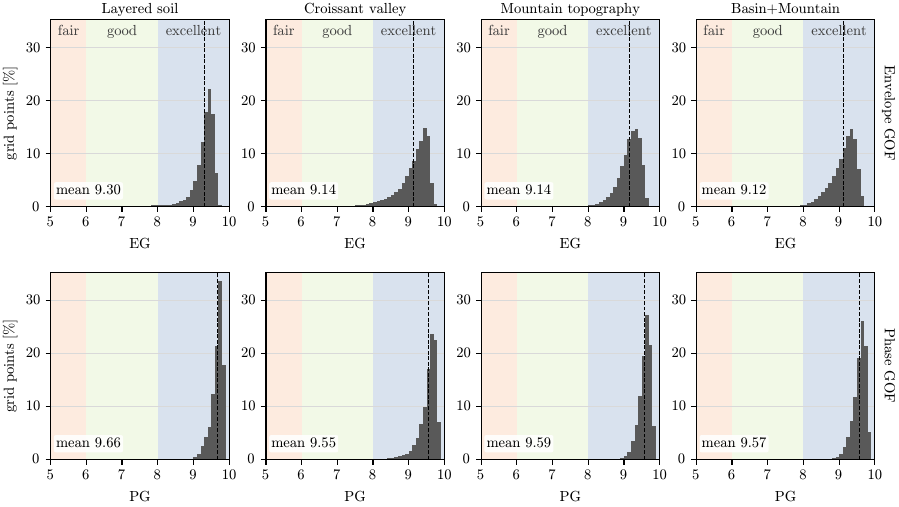}
    \caption{Distribution of the envelope (EG) and phase (PG) goodness-of-fit scores in the frequency range 0.1--3~Hz for each configuration, expressed as the percentage of surface grid points, over all test scenarios, within each score interval. The shaded bands mark the fit classes: excellent (8--10), good (6--8) and fair (4--6). The dashed line marks the mean value.}
    \label{fig:datasets_gof}
\end{figure}

The GOF metrics are evaluated across the full test set of each benchmark configuration in the frequency range 0.1--3~Hz.
For each test scenario, the scores are computed at every surface grid point and for all three displacement components, and then averaged over the grid points and components. The mean and standard deviation of these averages over the 50 test scenarios are reported in Table~\ref{tab:gof}, while Fig.~\ref{fig:datasets_gof} shows the distribution of the scores at the individual grid points. The scores of the individual components are given in Table~\ref{tab:gof_components} (Appendix~\ref{app:additional}).

\begin{figure}
    \centering
    \includegraphics[width=\linewidth]{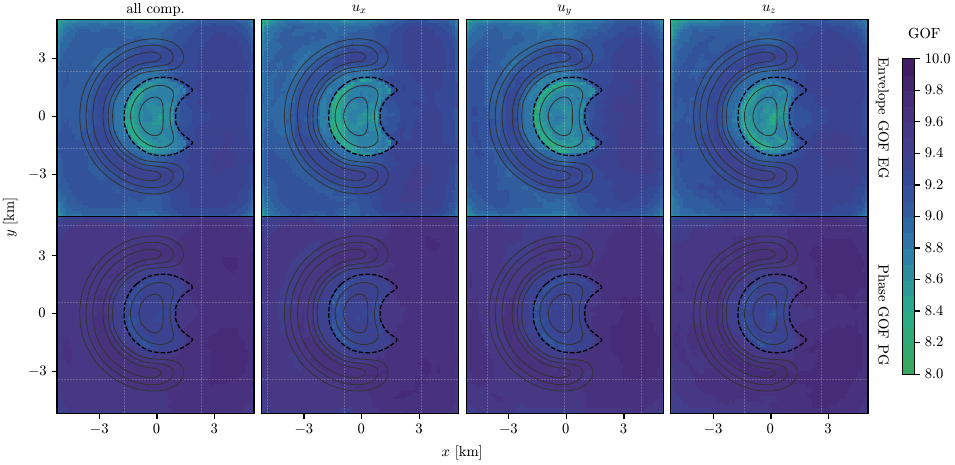}
    \caption{Combined Basin$+$Mountain --- envelope (EG) and phase (PG) GOF over the test set. Mean over the test scenarios at each grid point, for all components together and for each component.}
    \label{fig:gof}
\end{figure}

Across all configurations, the large majority of grid points falls in the excellent range, with mean EG between $9.12$ and $9.30$ and mean PG between $9.55$ and $9.66$. PG is consistently higher than EG across all configurations, suggesting that TFNO tends to reproduce the phases of the ground motion field more accurately than its amplitudes, in line with the observations of the previous sections. The Layered soil configuration obtains the highest scores, while the other three have similar mean EG scores ($9.12$--$9.14$), the lowest being that of the Basin$+$Mountain configuration. Where an alluvial basin is present, localized errors are concentrated inside the basin, consistent with the qualitative observations of the previous sections.
As an illustrative example, Fig.~\ref{fig:gof} shows a detailed visualization of the GOF scores for the Basin$+$Mountain configuration. The mean EG maps (top) confirm that the lowest envelope scores are concentrated inside the basin; on average, $u_z$ is reproduced only slightly more accurately than the horizontal components (Table~\ref{tab:gof_components}). PG remains uniformly high across the surface, further supporting the observation that phase errors are limited even where amplitude errors are more pronounced.

\begin{table}
    \centering
    \caption{Mean and standard deviation of the envelope (EG) and phase (PG) GOF scores in the frequency range 0.1--3~Hz for each configuration. The scores are averaged over all surface grid points and components of each scenario; the mean and standard deviation are then computed over the $n=50$ test scenarios. TFNO with Tucker rank = 0.1 and $\sim1$ M parameters.}
    \label{tab:gof}
    \begin{tabular}{lrr}
        \toprule
        Configuration
            & Envelope GOF
            & Phase GOF\\
        \midrule
        Layered soil
            & 9.30 $\pm$ 0.19 & 9.66 $\pm$ 0.11 \\
        Croissant valley
            & 9.14 $\pm$ 0.16 & 9.55 $\pm$ 0.15 \\
        Mountain topography
            & 9.14 $\pm$ 0.18 & 9.59 $\pm$ 0.11 \\
        Basin$+$Mountain
            & 9.12 $\pm$ 0.15 & 9.57 $\pm$ 0.10 \\
        \bottomrule
    \end{tabular}
\end{table}

\subsection{Comparison with FNO architecture}
\label{sec:comparison}

To assess the benefit of the tensorized formulation, the TFNO is compared with two FNO models on the Basin$+$Mountain configuration. The first is a standard FNO with the same backbone (Section~\ref{subsec:hyper}), which shows the effect of the Tucker factorization at fixed architecture. The second, denoted FNO-small, uses 2 Fourier layers and 32 hidden channels, so that its number of trainable parameters is comparable to that of the TFNO. This second comparison is designed to show that the accuracy does not depend merely on the number of parameters, but on how they are used: the TFNO retains the full backbone and compresses the spectral weights through a low-rank factorization, whereas FNO-small reduces the size of the network itself. In all models, the source parameters $\mathbf{s}$ and the time instant $t$ are provided as constant input channels on the surface grid, and all models are trained under identical conditions. The results are summarized in Table~\ref{tab:seismic_gof_variants}.

The TFNO and the standard FNO reach the same accuracy and comparable standard deviations across the test scenarios. However, the TFNO achieves this accuracy with about $1.0\times10^6$ trainable parameters, against $9.0\times10^6$ for the standard FNO, i.e.\ almost one order of magnitude fewer. Reducing the size of the standard FNO to a comparable parameter budget does not lead to the same result: FNO-small shows a clear drop in accuracy, particularly in the envelope score (EG $=8.62$ against $9.12$), indicating that simply decreasing the number of layers and channels limits the expressive capacity of the network. The low-rank Tucker factorization therefore provides a more effective way of reducing the model size, retaining the accuracy of the full FNO while substantially decreasing the number of parameters and the memory requirements.

\begin{table}
\centering
\small
\setlength{\tabcolsep}{4pt}
\caption{Envelope (EG) and phase (PG) goodness-of-fit scores of the model variants on the Basin$+$Mountain test set (mean $\pm$ standard deviation over $n=50$ test scenarios). All models are trained on the same 500 training simulations. FNO-small has 2 Fourier layers and 32 hidden channels.}
\label{tab:seismic_gof_variants}
\begin{tabular}{lrrr}
\toprule
  & TFNO & FNO & FNO-small\\
\midrule
EG & $9.12 \pm 0.15$ & $9.12 \pm 0.17$ & $8.62 \pm 0.21$ \\
PG & $9.57 \pm 0.10$ & $9.55 \pm 0.12$ & $9.32 \pm 0.13$ \\[4pt]
Parameters  & $\sim 1.0$ M & $\sim 9.0$ M & $\sim 1.1$ M \\
Tucker rank & 0.1 & -- & -- \\
\bottomrule
\end{tabular}
\end{table}

\subsection{Computational cost}
\label{sec:results_cost}

The computational cost of the surrogate must be assessed in two phases: the online phase, in which the trained model is used to predict new scenarios, and the offline phase, in which the model is built. In the online phase, the TFNO predicts the three-component surface displacement time histories of a new scenario in about 2 s on 8 CPU cores, whereas a \SPEED{} simulation requires 20--45~min on 56--112 CPU cores (Table~\ref{tab:speed_settings}). This corresponds to a reduction of the computational cost by three to four orders of magnitude in terms of core-hours, and makes the prediction time compatible with near-real-time use. The offline phase, in contrast, requires the full-order simulations used to build the dataset and the training of the network, which takes about 8~h on a single NVIDIA L40S GPU. The surrogate therefore pays off when the number of scenarios to be evaluated considerably exceeds the number of simulations used for training, particularly where rapid prediction estimates or numerous scenarios are required.

\begin{figure}
    \centering
    \includegraphics[width=0.75\linewidth]{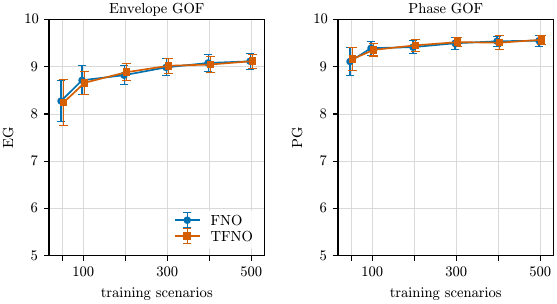}
    \caption{Envelope (EG) and phase (PG) goodness-of-fit scores of the TFNO and of the FNO as a function of the number of training scenarios, for the Basin+Mountain configuration. Markers indicate the mean over the test scenarios and error bars the standard deviation.}
\label{fig:ablation}
\end{figure}

Since the offline cost is dominated by the full-order simulations, the number of simulations required for training is a key factor. Each benchmark dataset comprises 600 simulations, 500 of which are used for training; however, this number is not strictly necessary to obtain an accurate surrogate. As shown in Fig.~\ref{fig:ablation}, which reports the GOF scores as a function of the number of training scenarios, excellent scores are already obtained with as few as 50 simulations, and the accuracy improves progressively with the size of the training set, approaching a plateau beyond which additional simulations yield diminishing returns. This data efficiency is a direct consequence of the region-specific design of the surrogate, which is trained on an assigned geological configuration capturing the specificity of the region under study. It contrasts with approaches trained on large ensembles of randomly generated geological models \citep{lehmann20243d,lehmann2025multiple}, which address a more general problem but require substantially larger datasets. The combination of accuracy, fast inference and limited training data makes the proposed approach particularly suited to region-specific applications, where the number of affordable full-order simulations is inherently limited.

\section{Conclusions}
\label{sec:conclusions}

This work developed and verified a surrogate model based on the Tensorized Fourier Neural Operator (TFNO) for the rapid prediction of three-component surface displacement wavefields, for prescribed 3D geological and topographical configurations, under varying point-source $\Mw\,4.6$ earthquake scenarios. To this end, we introduced four benchmark datasets of visco-elastic wave propagation in complex 3D heterogeneous media, generated by full-order spectral-element simulations with the code \SPEED{} up to a maximum frequency of 3~Hz.

By addressing specific site conditions, spanning from 1D horizontally layered media to 3D subsoil and topographic irregularities, these datasets complement existing benchmarks for data-driven seismic surrogates, in which alluvial basins and surface topography have so far been considered only to a limited extent. Although the benchmarks remain canonical and should be regarded as controlled tests rather than as realistic case studies, they capture the main physical mechanisms of local site response that control ground shaking in real cases, namely 1D resonance in layered soil deposits, basin amplification effects with strong impedance contrasts, and focusing and diffraction effects by topographic reliefs with complex geometries.

Tested on all four configurations, the TFNO surrogates accurately reconstruct the full surface wavefield in all three spatial components, achieving mean envelope (EG) and phase (PG) goodness-of-fit scores of 9.1--9.3 and 9.5--9.7, respectively, in the frequency range 0.1--3~Hz, i.e. within the excellent range. Phase is reproduced more accurately than amplitude, and the lowest scores are found inside the basin. As a limitation, the reliable frequency range is about 1.5~Hz in the softest basin soils with minimum $v_S$ of 500~m~s$^{-1}$, mainly owing to the $64\times64$ grid sampling, while, for stiffer sites, it extends to about 3~Hz, a limit posed by the frequency resolution of the full-order models.
The low-rank tensorized formulation reaches the same accuracy as the standard FNO with almost one order of magnitude fewer trainable parameters (about 1 million against 9 million). Once trained, the TFNO predicts a complete scenario in about 2 s, reducing the computational cost by three to four orders of magnitude with respect to a full-order simulation, and accurate predictions are already obtained with as few as 50 training simulations.

Building on these results, future developments will address the modelling of finite-fault earthquake sources with heterogeneous co-seismic slip, in order to represent moderate-to-large earthquakes, as well as the application to realistic case studies with detailed geology and topography derived from field data. For the latter, validation against recorded ground motions will represent an important step forward. A further development concerns the extension of the surrogate to higher frequencies, which are needed to produce broadband ground-motion predictions suitable for earthquake engineering applications. To this end, specific techniques will be investigated, such as frequency-weighted loss functions, multistage residual training, and generative corrections of the neural-operator output \citep{perroneIntegratingFourierNeural2025,oommenIntegratingNeuralOperators2025}, in combination with higher-resolution full-order models.

\section*{Acknowledgments}
The PhD scholarship of LB is funded by \'Electricit\'e de France (EDF).
The \SPEED{} simulations and the
neural-network training were performed on the LABC computing infrastructure of the
Department of Civil and Environmental Engineering (DICA), Politecnico di Milano.

\noindent\textit{Author contributions.}
MM: Conceptualization, Data curation, Investigation, Methodology (deep learning),
Software, Visualization, Writing -- original draft, Writing -- review \& editing.
LB: Data curation, Formal analysis, Methodology (numerical simulations),
Visualization, Writing -- review \& editing.
FG: Methodology, Supervision.
AM: Supervision, Writing -- review \& editing.
CS: Data curation, Resources, Supervision, Writing -- review \& editing.
AF: Conceptualization, Project administration, Resources, Supervision,
Writing -- review \& editing.

\noindent\textit{Use of AI-assisted tools.} During the preparation of this work the
authors used Claude (Anthropic) to improve the language and readability of the
manuscript. After using this tool, the authors reviewed and edited the content as
needed and take full responsibility for the content of the publication.

\noindent\textit{Conflicts of interest.} The authors declare no conflicts of interest.

\section*{Data availability}
This manuscript is currently under review. The four benchmark datasets introduced in this study and the code used to train and evaluate the surrogates will be made openly available upon publication. The code builds on the \textsc{neuraloperator} library \citep{kossaifi2025librarylearningneuraloperators} and on \textsc{pytorch} \citep{paszke2019pytorch}. The spectral-element code \SPEED{} \citep{mazzieriSPEEDSPectralElements2013} is open source and available at \url{https://speed.mox.polimi.it/}.

\bibliographystyle{abbrvnat}
\bibliography{bibliography}

\appendix
\section{Geometry of the mountain ridge}
\label{app:mountain}

\begin{figure}
    \centering
    \includegraphics{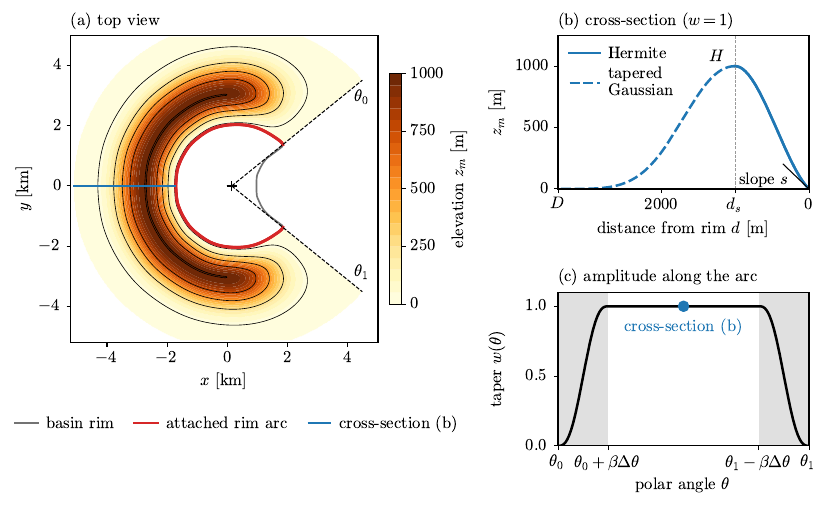}
    \caption{Geometry of the mountain ridge: (a) plan view of the ridge along the basin rim, (b) cross-section normal to the rim (no taper) and (c) taper value with polar angle.}
    \label{fig:mountain_geometry}
\end{figure}

The topographic feature is a crescent-shaped ridge that follows an arc of the basin rim, as shown in Fig.~\ref{fig:mountain_geometry}(a). Polar coordinates $(r,\theta)$ are taken about the origin, with $\theta$ the anticlockwise angle, and the ridge is attached to the rim between $\theta_0$ and $\theta_1$. Let $R(\theta)$ denote the rim radius and $s(\theta)$ the local outward slope of the rim, both taken from the rim nodes; the distance measured outward from the rim is $d=r-R(\theta)$. Along the arc, the ridge has the same type of cross-section, taken normal to the rim and shown in Fig.~\ref{fig:mountain_geometry}(b): starting from the rim with slope $s$, the ground rises along a cubic Hermite curve to a summit of height $H$ at distance $d_s$, where its slope is zero, and then decays along a Gaussian curve of width $\sigma_\mathrm{G}$,
\begin{equation}
p(d,s)=
\begin{cases}
s\,d_s\,h_{10}(d/d_s)+H\,h_{01}(d/d_s), & 0\le d\le d_s,\\[3pt]
H\exp\!\left[-\tfrac12\bigl((d-d_s)/\sigma_\mathrm{G}\bigr)^2\right], & d_s<d<D,
\end{cases}
\label{eq:radial_profile}
\end{equation}
with $D=d_s+3\sigma_\mathrm{G}$, $h_{10}(u)=u^3-2u^2+u$ and $h_{01}(u)=-2u^3+3u^2$. To obtain a surface that is flat outside the ridge, two smooth tapers are applied. The first brings the Gaussian flank to zero at $d=D$; the second reduces the ridge height to zero at the two ends of the arc over a fraction $\beta$ of its angular extent $\Delta\theta=\theta_1-\theta_0$, as shown in Fig.~\ref{fig:mountain_geometry}(c):
\begin{equation}
z_m(r,\theta)=w(\theta)\,p(d,s)\bigl[1-S(\xi)\bigr],
\qquad
w(\theta)=S\!\left(\tfrac{v}{\beta}\right)S\!\left(\tfrac{1-v}{\beta}\right),
\label{eq:height_field}
\end{equation}
where $v=(\theta-\theta_0)/\Delta\theta$, $\xi=\operatorname{clip}\bigl((d-d_s)/(D-d_s),0,1\bigr)$, and $S(q)=6q^5-15q^4+10q^3$ is the quintic smootherstep, clipped to $[0,1]$, whose first and second derivatives vanish at both ends. The surface is therefore flat ($z_m=0$) outside the region $\theta_0\le\theta\le\theta_1$, $0\le d\le D$. The parameter values are listed in Table~\ref{tab:mountain_parameters}.

\begin{table}
\centering
\caption{Parameters of the mountain ridge (lengths in m).}
\label{tab:mountain_parameters}
\begin{tabular}{lrl}
\toprule
Symbol & Value & Meaning \\
\midrule
$\theta_0,\ \theta_1$ & $39^\circ,\ 321^\circ$ & angular extent of the attached rim arc \\
$\beta$ & $0.20$ & along-arc taper length (fraction of the arc, each end) \\
$H$ & $1000$ & summit height above the reference plane \\
$d_s$ & $1000$ & rim-to-summit distance \\
$\sigma_\mathrm{G}$ & $800$ & Gaussian flank width \\
$D=d_s+3\sigma_\mathrm{G}$ & $3400$ & outer extent of the ridge \\
$\tan^{-1}s_{\max}$ & $35^\circ$ & upper limit on the rim slope \\
\bottomrule
\end{tabular}
\end{table}

\section{Additional material}
\label{app:additional}

\begin{figure}
    \centering
    \includegraphics[width=0.8\textwidth]{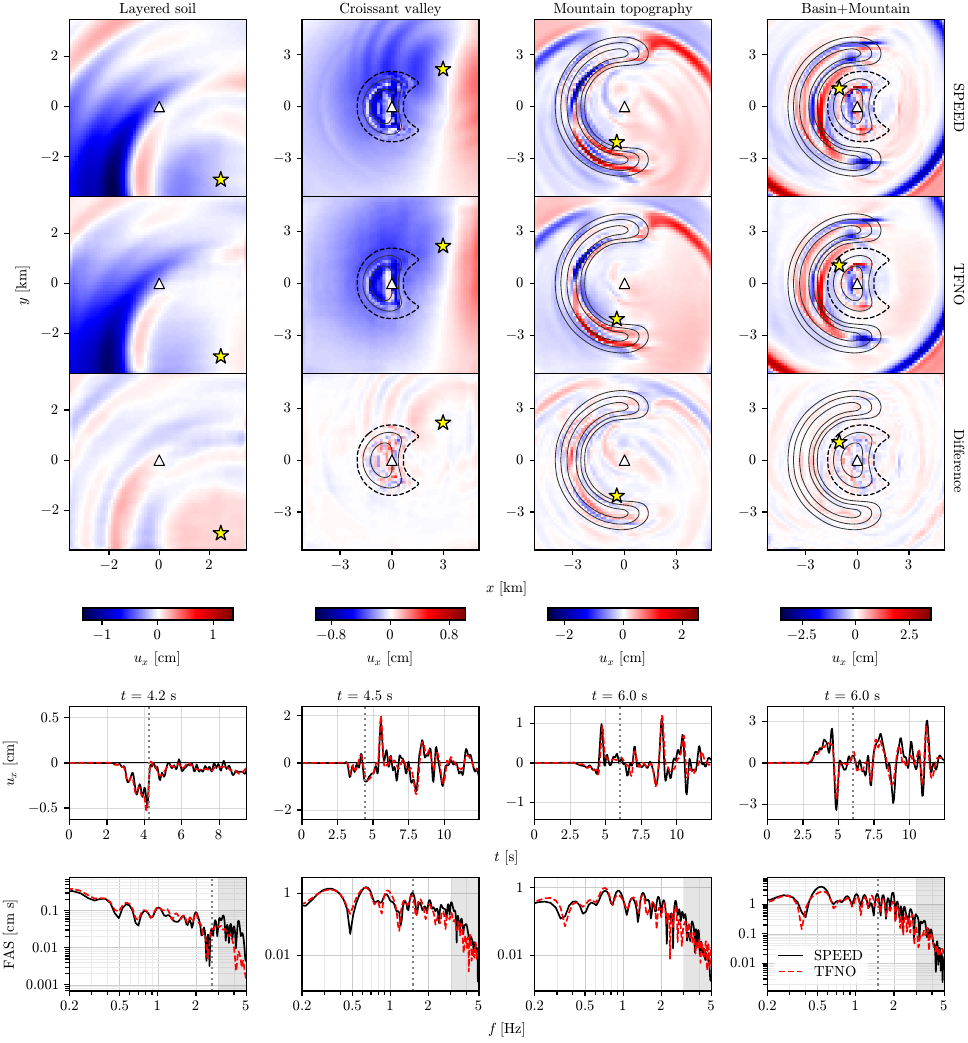}
    \caption{Snapshots of the $u_x$ component for the representative (median-error) test scenario of each configuration: \SPEED{} reference, TFNO prediction and signed error $u_x^{\mathrm{TFNO}} - u_x^{\mathrm{SPEED}}$.}
    \label{fig:4_cases_with_err}
\end{figure}

Fig.~\ref{fig:4_cases_with_err} gives an overview of the performance of TFNO on all benchmarks. For each benchmark, the $u_x$ component computed with \SPEED{} is compared with the TFNO prediction at a single time instant, together with the corresponding signed error.

Table~\ref{tab:gof_components} complements Table~\ref{tab:gof} by reporting the EG and PG scores of each displacement component.

\begin{table}
    \centering
    \small
    \setlength{\tabcolsep}{4pt}
    \caption{Envelope (EG) and phase (PG) GOF scores of the TFNO in the frequency range 0.1--3~Hz, for all components together and for each component (mean $\pm$ standard deviation over $n=50$ test scenarios, after averaging over the surface grid points of each scenario).}
    \label{tab:gof_components}
    \begin{tabular}{llrrrr}
        \toprule
        Configuration & GOF & All components & $u_x$ & $u_y$ & $u_z$ \\
        \midrule
        \multirow{2}{*}{Layered soil} & EG & 9.302 $\pm$ 0.185 & 9.262 $\pm$ 0.252 & 9.272 $\pm$ 0.180 & 9.372 $\pm$ 0.172 \\
         & PG & 9.660 $\pm$ 0.109 & 9.618 $\pm$ 0.171 & 9.627 $\pm$ 0.140 & 9.736 $\pm$ 0.073 \\[4pt]
        \multirow{2}{*}{Croissant valley} & EG & 9.144 $\pm$ 0.155 & 9.157 $\pm$ 0.182 & 9.168 $\pm$ 0.132 & 9.106 $\pm$ 0.178 \\
         & PG & 9.548 $\pm$ 0.150 & 9.549 $\pm$ 0.197 & 9.562 $\pm$ 0.120 & 9.534 $\pm$ 0.158 \\[4pt]
        \multirow{2}{*}{Mountain topography} & EG & 9.144 $\pm$ 0.177 & 9.126 $\pm$ 0.190 & 9.138 $\pm$ 0.191 & 9.167 $\pm$ 0.161 \\
         & PG & 9.586 $\pm$ 0.105 & 9.572 $\pm$ 0.119 & 9.575 $\pm$ 0.124 & 9.611 $\pm$ 0.087 \\[4pt]
        \multirow{2}{*}{Basin$+$Mountain} & EG & 9.119 $\pm$ 0.149 & 9.104 $\pm$ 0.177 & 9.105 $\pm$ 0.157 & 9.149 $\pm$ 0.125 \\
         & PG & 9.571 $\pm$ 0.097 & 9.560 $\pm$ 0.114 & 9.560 $\pm$ 0.110 & 9.594 $\pm$ 0.076 \\
        \bottomrule
    \end{tabular}
\end{table}

\begin{figure}
    \centering
    \includegraphics[width=0.7\textwidth]{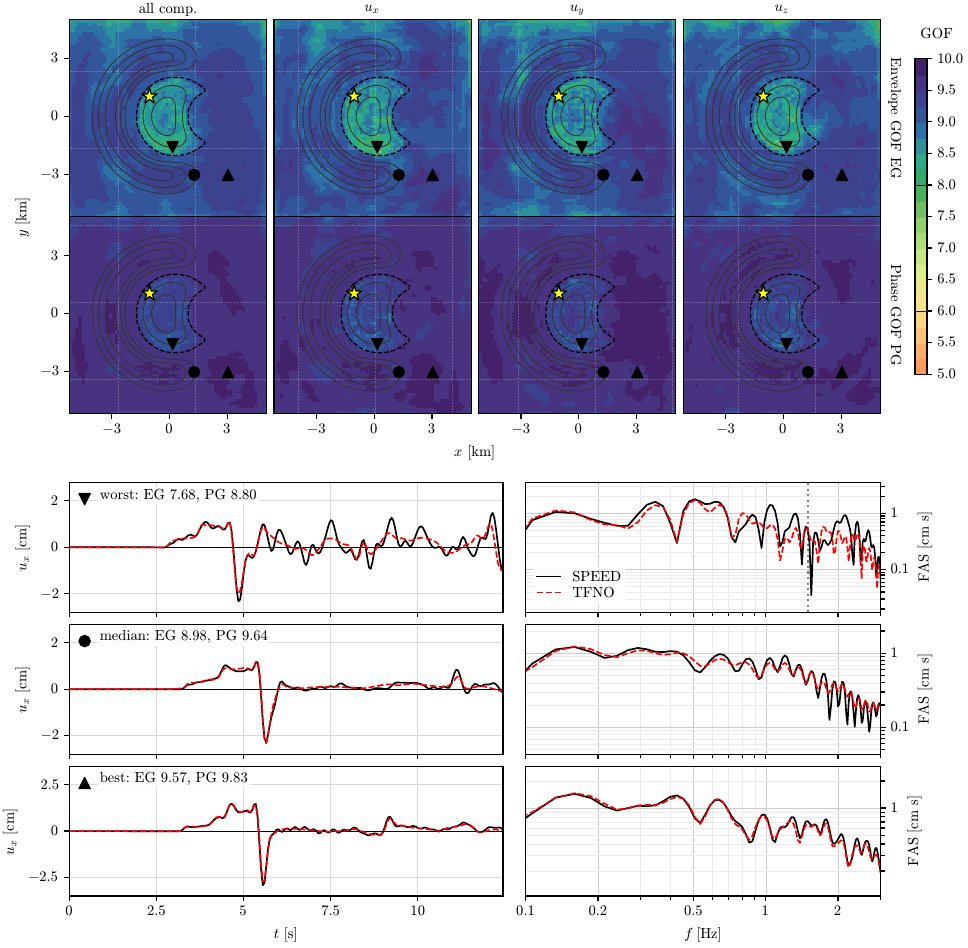}\\[0.5cm]
    \includegraphics[width=0.5\textwidth]{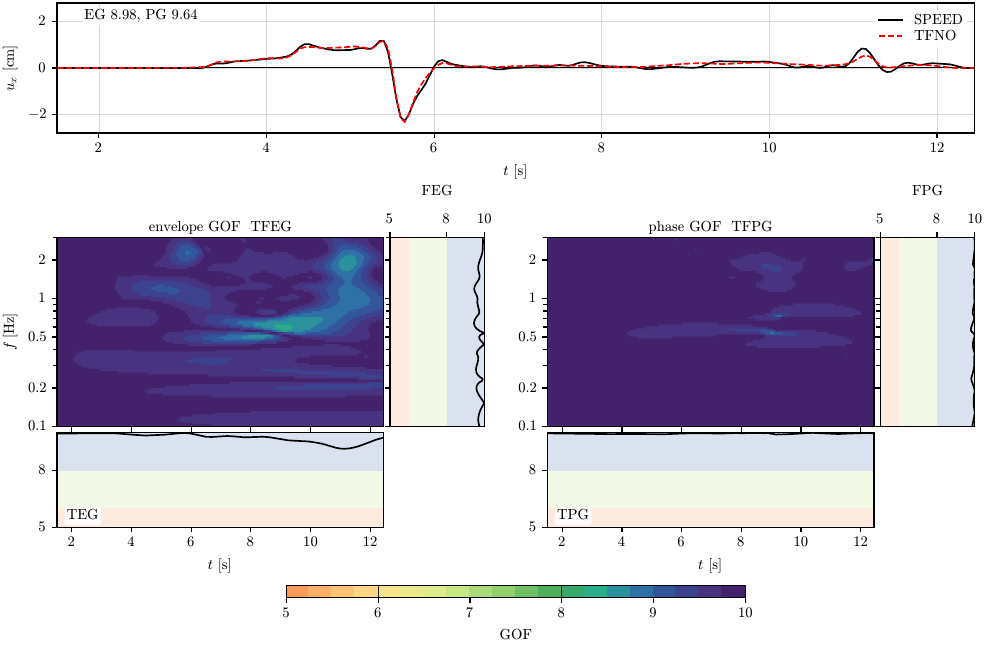}
    \caption{Basin$+$Mountain benchmark. Top: spatial distribution of the envelope and phase GOF, as a combined score and for each displacement component, with time histories and FAS at the receivers with the worst, median and best scores. Bottom: time--frequency envelope and phase GOF at the median receiver.}
    \label{fig:complete_gof}
\end{figure}

Fig.~\ref{fig:complete_gof} examines the goodness-of-fit (GOF) criteria of \citet{kristekovaTimefrequencyMisfitGoodnessoffit2009} in more detail for a single scenario of the Basin$+$Mountain benchmark. The maps at the top show the spatial distribution of the envelope and phase GOF, both as a combined score and for each displacement component. The lowest scores occur along the edges of the basin and of the topography. Three receivers, marked on the maps, correspond to the worst, median and best scores. Their time histories and Fourier amplitude spectra (FAS) are shown below the maps for the $x$ displacement component.

The bottom panels show the time--frequency GOF analysis of the $x$ component at the median receiver. On the left, the time--frequency envelope GOF (TFEG) is shown with its two marginal curves: the time envelope GOF (TEG), which gives the envelope score at each time instant, and the frequency envelope GOF (FEG), which gives the envelope score at each frequency. On the right, the time--frequency phase GOF (TFPG) is shown in the same way, with the time phase GOF (TPG) and the frequency phase GOF (FPG).

\end{document}